\documentclass[11pt]{article}
\usepackage[T1]{fontenc}
\usepackage{lmodern}
\usepackage[a4paper,margin=28mm]{geometry}
\usepackage{amsmath,amssymb,amsthm,mathtools}
\usepackage{bm}
\usepackage{graphicx}
\usepackage{bbm}
\usepackage{microtype}
\usepackage[hidelinks]{hyperref}
\hypersetup{pdftitle={Generalized Newman's Conjecture for Real-Dimensional Zeta Functions}}
\allowdisplaybreaks[2]

\newtheorem{theorem}{Theorem}
\newtheorem{lemma}[theorem]{Lemma}
\newtheorem{corollary}[theorem]{Corollary}
\theoremstyle{remark}

\newcommand{\RR}{\mathbb R}
\newcommand{\CC}{\mathbb C}

\newcommand{\ZZ}{\mathbb Z}
\newcommand{\NN}{\mathbb N}
\newcommand{\TT }{\mathbb{T}} 
\newcommand{\bS}{\{z\in\CC:|z|=1\}}
\newcommand{\Log}{\operatorname{Log}}

\newcommand{\Rea}{\operatorname{Re}}
\newcommand{\Ima}{\operatorname{Im}}
\newcommand{\nextline}{\nonumber \\ }
\newcommand{\im}{\mathbbm{i}}
\newcommand{\lb}{\left( }
\newcommand{\lk}{\right) }
\newcommand{\thist}{t}

\title{\bfseries Generalized Newman's Conjecture for Real-Dimensional Zeta Functions}
\author{Xingpao Suo}
\date{15 November 2026}

\begin{document}
	\maketitle
	
	\begin{abstract}
		We study a de Bruijn--Newman problem for the zeta functions defined by real powers of the Jacobi theta function. For every real dimension $D>0$, we prove that the associated Newman constant is finite and nonnegative, and that it depends continuously on $D$. The proof uses a negative-time Gaussian approximation, uniform estimates for high zeros at positive time, and the local splitting of multiple real zeros.
	\end{abstract}
	
	\tableofcontents
	
	\section{Introduction and Main Results}
	% \addcontentsline{toc}{section}{Main Results}
	
	For $D\in\RR^+$, we define the $D$-dimensional zeta function by
	\begin{align}
		\zeta_D(s)
		&= \frac{\pi^s}{\Gamma(s)}\int_0^\infty (\theta(t)^D - 1) t^{s-1}\,dt,\qquad \Rea s>\frac D2, \label{equ:def_zeta_D} 
	\end{align}
	where 
	\begin{align}
		\theta(t) &= \sum_{n\in\ZZ} e^{-\pi n^2 t}.  \label{equ:def_theta} 
	\end{align}
	The terminology is motivated by the fact that, for $D\in\NN$,
	\[
	\zeta_D(s)
	= \sum_{\bm n\in\ZZ^D\setminus\{\bm 0\}}\frac{1}{|\bm n|^{2s}},
	\]
	where $\bm n=(n_1,n_2,\ldots,n_D)$ and
	$|\bm n|=\sqrt{n_1^2+n_2^2+\cdots+n_D^2}$.
	In particular, for $D=1$ the function reduces to the Riemann zeta function up to a rescaling of its argument,
	$\zeta_1(s)=2\zeta(2s)$, while for $D=2$ we have
	$\zeta_2(s)=4\zeta(s)L(s,\chi_{-4})$.
	
	We then introduce the corresponding completed function
	% Unreferenced equation label (inactive): \label{equ:def_xi}
\begin{align}
	\xi_D(s)
	:=s\left(s-\frac D2\right)\pi^{-s}\Gamma(s)\zeta_D(s). \nonumber
\end{align} 
	Jacobi's theta-function modular formula,
	\(
	\theta(t)=t^{-1/2}\theta(t^{-1}),
	\)
	implies the functional equation
	\begin{align}
		\xi_D(s)=\xi_D\left(\frac D2-s\right). \nonumber
\end{align}
	Shifting the center of symmetry to the origin and rotating the variable, we define
	\begin{align}
		H_D(z):=\xi_D\left(\frac D4+\im z\right). \nonumber
\end{align}
	The function $H_D$ admits the Fourier representations
	\begin{align}
		H_D(z)
		&=\int_0^\infty \Phi_D(t)\cos(z\log t)\,dt \nextline
		&=\int_\RR K_D(t)e^{\im tz}\,dt, \nonumber
\end{align}
	where
	\begin{align}
		\Phi_D(t)
		:=\left[(\theta(t)^D)'t^{\frac D2+1}\right]'t^{-\frac D4},\nonumber
	\end{align}
	and
	\begin{align}
		K_D(t)
		&:=\Phi_D(e^t)e^t \nextline
		&=\left(\partial_t^2-\left(\frac D4\right)^2\right)
		\left[e^{\frac D4t}\theta(e^t)^D\right].\nonumber
	\end{align}
	Here the prime denotes differentiation with respect to $t$.
	In deriving these representations, we use the identity
	$t^{-1}\Phi_D(t^{-1})=t\Phi_D(t)$.
	
	The Fourier representation immediately gives
	$H_D(\bar z)=\overline{H_D(z)}$ and $H_D(-z)=H_D(z)$.
	Nevertheless, the zeros of $H_D$ need not all be real.
	For $D=1$, all zeros are real if and only if the Riemann hypothesis holds. For $D=2$, this condition is equivalent to the conjunction of the Riemann hypothesis for $\zeta(s)$ and the generalized Riemann hypothesis for $L(s,\chi_{-4})$.
	For other dimensions, one cannot generally expect all zeros to be real.
	Indeed, the four-square formula
\[
 \zeta_4(s)=8(1-4^{1-s})\zeta(s)\zeta(s-1)
\]
shows that a nontrivial zero of $\zeta$ gives a zero of $\xi_4$ off the line $\Rea s=1$; see~\cite[Eq.~(5)]{TS}, where the normalization is $\zeta_D(s)=2\zeta^{(D)}(2s)$.
	
	Motivated by the work of Rodgers and Tao~\cite{RT} and Dobner~\cite{Dobner}, we consider a generalized de Bruijn--Newman problem.
	Under evolution by the backward heat equation, let $H_{D,t}(z)$ denote the deformed function.
	We ask whether there exists a threshold $\Lambda(D)$ such that $H_{D,t}$ has only real zeros whenever $t\ge \Lambda(D)$, and whether $\Lambda(D)$ depends continuously on $D$.
	Our main result answers both questions.
	
	\begin{theorem} \label{the:main}
		Let $S_D$ be the set of real parameters $t$ for which the entire function
		\begin{align}
			H_{D,t}(z)
			=\int_\RR e^{tu^2}K_D(u)e^{\im zu}\,du \nonumber
\end{align}
		has only real zeros, and define $\Lambda(D)=\Lambda_D:=\inf S_D$.
		Then the following statements hold:
		\begin{enumerate}
			\item For every $D\in\RR^+$,
			\[
			S_D=[\Lambda(D),\infty),
			\qquad 0\leq\Lambda_D<\infty.
			\]
			Moreover, for every $\thist>0$, the function $H_{D,-\thist}$ has infinitely many nonreal zeros whose imaginary parts are unbounded both above and below.
			\item For every $D>0$ and $t>0$, all zeros of $H_{D,t}$ with sufficiently large $|\Rea z|$ are real and simple. More precisely, for every compact interval $K\subset(0,\infty)$ and every $I=[\epsilon,M]\subset(0,\infty)$, there is a common $T>0$ such that this conclusion holds for $|\Rea z|>T$, uniformly for $D\in K$ and $t\in I$. 
			\item For every $D_0>0$,
			\[
			\lim_{D\to D_0}\Lambda(D)=\Lambda(D_0).
			\]
			This includes the case $\Lambda(D_0)=0$.
		\end{enumerate}
	\end{theorem}
	 
	 Dobner's theorem~\cite{Dobner} establishes nonnegativity for the extended Selberg class. Its assumptions include an ordinary Dirichlet series absolutely convergent for $\Rea s>1$, a specified pole condition, and a gamma-factor functional equation centered at $1/2$; see~\cite[Section~2]{Dobner}. The center for $\xi_D$ is $D/4$. Rescaling the variable puts the center at $1/2$, but replaces $n^{-s}$ by $(n^{D/2})^{-s}$; translating the variable instead changes the pole location. Thus the center alone, or the parity of $D$, does not decide whether all the assumptions of Dobner's theorem hold. We apply his method directly to the present family and prove the needed estimates. The continuous parameter $D$ also provides a natural setting in which to study the dependence of the threshold on the dimension. Related theta-power zeta functions were studied by Lagarias and Rains~\cite{LR} and by Trav\v{e}nec and \v{S}amaj~\cite{TS}.

\begin{figure*}[htbp]
		\centering 
		\includegraphics[width=0.8\linewidth ]{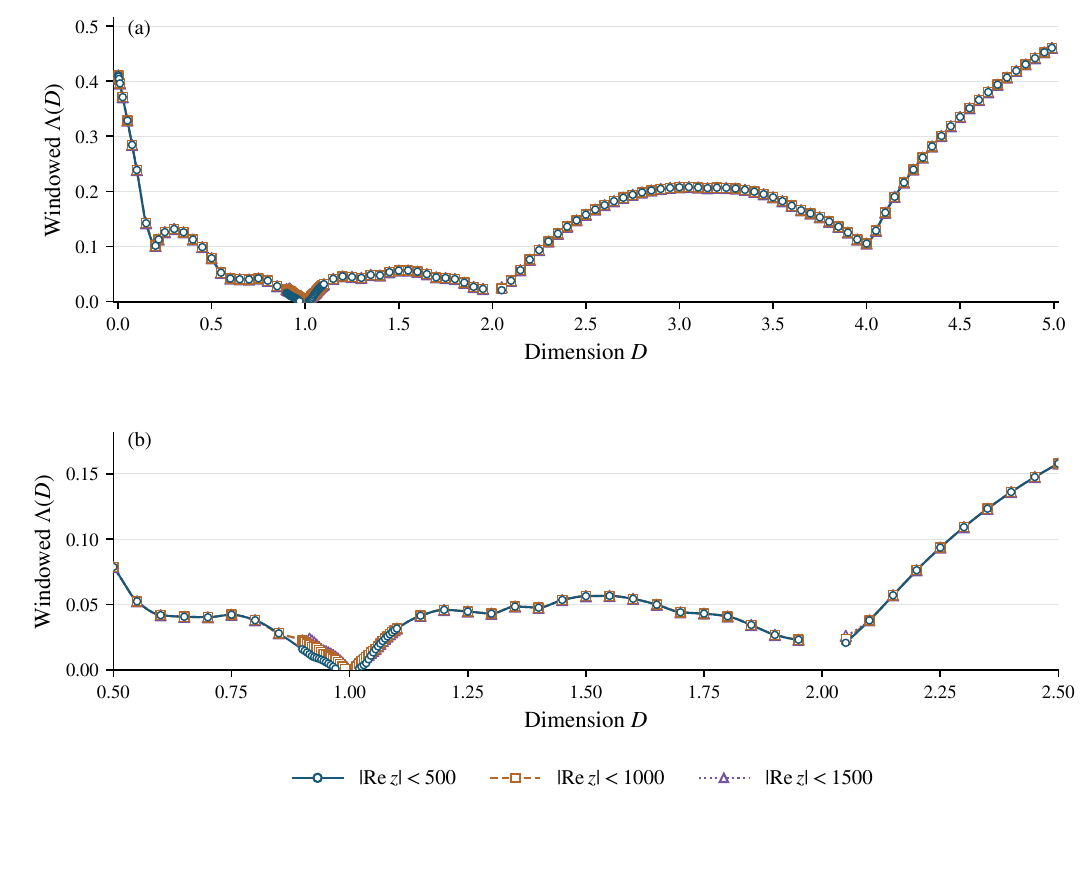}
		\caption{Finite-window numerical lower-bound data for $\Lambda(D)$. Panel (b) enlarges panel (a) near $D=1$ and $D=2$. The curves use the indicated real-part cutoffs. Missing certificates do not imply $\Lambda(D)=0$. \label{fig:LD} }
	\end{figure*}

	Point 2 of Theorem~\ref{the:main} helps explain why finite-window searches are useful. Figure~\ref{fig:LD} shows numerical lower-bound data from three such searches. A certified nonreal zero at time $t$ gives $t<\Lambda(D)$, but a finite search does not by itself give an exact value or a global upper bound. Lines between sampled dimensions are visual guides. We use the term \textit{phase transition} informally for a possible point where the derivative of $\Lambda(D)$ is discontinuous.  Finding and explaining possible transition points remains an interesting question.
	
	We now outline the proof strategy.
	First, we show that all zeros of $H_D$ lie in a horizontal strip.
	More precisely, for each $D>0$ there exists a constant $\Delta_D$ such that
	\begin{align}
		H_D(z_0)=0
		\quad\Longrightarrow\quad
		|\Im z_0|\leq\Delta_D. \nonumber
\end{align}
	For $t\ge0$, de Bruijn's theorem~\cite[Theorems~10 and~13]{dB}, in the normalization of \cite[Theorem~1]{Newman}, implies that every zero $z_0(t)$ of $H_{D,t}$ lies in the narrower strip
	\begin{align}
		|\Im    z_0(t)    |
		\leq\sqrt{\max\{\Delta_D^2-2t,0\}}. \nonumber
\end{align}
	Consequently, there exists a real number $\Lambda(D)$ such that all zeros of $H_{D,t}$ are real whenever $t>\Lambda(D)$.
	
	To establish $\Lambda(D)\geq0$, it suffices to show that $H_{D,t}$ has nonreal zeros for negative time:
	For $\thist>0$, we use the asymptotic relation
	\begin{align}
		\frac{\xi_{D,-\thist}\bigl(w+2\thist\Log(w/\pi)\bigr)}
		{\gamma_D(w)e^{\thist\Log^2(w/\pi)}}
		=F_{D,\thist}(w)+O(y^{-1}), \nonumber
\end{align}
	where
	\begin{align}
		\gamma_D(s)
		&=s\left(s-\frac D2\right)\pi^{-s}\Gamma(s), \nonumber
\end{align}
	\begin{align}
		\xi_{D,t}(s)
		&=H_{D,t}\left(-\im\left(s-\frac D4\right)\right), \nonumber
\end{align}
	and
	\begin{align}
		F_{D,\thist}(w)
		&=\sum_{n\geq1}r_D(n)e^{-\thist(\log n)^2}n^{-w}. \label{equ:def_FDk}
	\end{align}
	The coefficients $r_D(n)$ are defined by the expansion
	\begin{align}
		\Theta(q)^D
		&=1+\sum_{n\geq1}r_D(n)q^n, \nonumber
\end{align}
	with
	\begin{align}
		\Theta(q):=\sum_{n\in\ZZ}q^{n^2}. \nonumber
\end{align}
	
	We show that $F_{D,\thist}(w)$ has zeros with arbitrarily large imaginary parts in a vertical strip.
	Since
	\[
	\Re\bigl(w+2\thist\Log(w/\pi)\bigr)
	=\Re w+2\thist\log(|w|/\pi),
	\]
	the implication
	\[
	\Im w_0\to\infty
	\quad\Longrightarrow\quad
	\Re\bigl(w_0+2\thist\Log(w_0/\pi)\bigr)\to\infty
	\]
	shows how these zeros give rise to zeros of the deformed function arbitrarily far from the real axis.
	
To prove part 2, we decompose $\xi_{D,t}(s)$ into two terms:
\begin{align}
	\xi_{D,t}(\sigma+\im\tau)
	= P_{D,t}(\sigma+\im\tau)
	+ P_{D,t}\left(\frac D2-\sigma-\im\tau\right). \nonumber
\end{align}
Thus, at any zero $\sigma_0+\im\tau_0$ of $\xi_{D,t}$, we have
\begin{align}
	\left|P_{D,t}(\sigma_0+\im\tau_0)\right|
	&= \left|P_{D,t}\left(\frac D2-\sigma_0-\im\tau_0\right)\right|
	\nonumber\\
	&= \left|P_{D,t}\left(\frac D2-\sigma_0+\im\tau_0\right)\right|,
	\label{equ:PP}
\end{align}
where the second equality follows from
$P_{D,t}(\overline{s})=\overline{P_{D,t}(s)}$.
We will prove that, for sufficiently large $\tau$, the function
$\sigma\mapsto |P_{D,t}(\sigma+\im\tau)|$ is strictly increasing
on the fixed interval under consideration, which contains both
$\sigma_0$ and $D/2-\sigma_0$.
For sufficiently large $\tau_0$, Eq.~\eqref{equ:PP} therefore implies
$\sigma_0=D/2-\sigma_0$, and hence $\sigma_0=D/4$.

	Finally, to prove the continuity of $\Lambda(D)$, fix $D_0>0$ and choose
	$t_l<\Lambda(D_0)$ and $t_h>\Lambda(D_0)$.
	For $t_l$, the function $H_{D_0,t_l}$ has a nonreal zero.
	We may enclose such a zero in a small circle disjoint from the real axis.
	As $D$ varies in a sufficiently small neighborhood of $D_0$, the corresponding zeros remain inside this circle, preventing a downward jump in $\Lambda(D)$.
	
	For $t_h$, point 2 of the theorem controls all sufficiently high zeros uniformly for $D$ near $D_0$. The remaining zeros lie in a bounded rectangle. We will prove that the zeros of $H_{D_0,t_h}$ in this rectangle are real and simple.
	Under sufficiently small variations of $D$, these zeros cannot leave the real axis.
	This rules out an upward jump in $\Lambda(D)$ and completes the continuity argument.
	
   \section{The \texorpdfstring{$D$}{D}-dimensional zeta function}
   In this section, we continue $\zeta_D(s)$ analytically and prove bounds in a right half-plane and in fixed vertical strips. We use $K=[D_-,D_+]\subset(0,\infty)$ for a compact interval of dimensions whenever uniformity in $D$ is required.

   Our analysis uses the theta function defined in Eq.~(\ref{equ:def_theta}) and its modular identity $\theta(t)=t^{-1/2}\theta(t^{-1})$; see~\cite[Eq.~20.7.32]{DLMF}. The defining series gives
   \begin{align}
   	    \theta(t ) - 1 = O( e^{ - \pi t }) , t > 1 \nonumber
\end{align} 
   and 
   \begin{align}
   	    \theta(t) =  \frac{1}{\sqrt{t}} + O(t^{-1/2}e^{-\pi / t }),  0< t < 1. \nonumber
\end{align}
   Writing $s=\sigma+\im\tau$, we see that the integral in Eq.~(\ref{equ:def_zeta_D}) converges for $\sigma>D/2$. To continue the function, split the integral in Eq.~\eqref{equ:def_zeta_D} and use the modular identity. This gives 
   \begin{align}
   	\int_0^\infty \psi_D(t) t^{s-1} dt  &= \int_1^\infty \psi_D(t) t^{s-1} dt  + \int_0^1 \psi_D(t) t^{s-1} dt \nextline  
   	& = \int_1^\infty \psi_D(t) t^{s-1} dt + \int_0^1 \psi_D(t^{-1})  t^{s-\frac{D}{2} - 1} dt  
   	+ \int_0^1 \left( t^{s - \frac{D}{2} -1} -  t^{s - 1}\right)dt  \nextline 
   	& = \int_1^\infty \psi_D(t) t^{s-1} dt + \int_1^\infty \psi_D(t) t^{\frac{D}{2}-1-s} dt + 
   	\frac{1}{s-\frac{D}{2}} - \frac{1}{s}\nextline 
   	& = \int_1^\infty \psi_D(t) \left( t^{s} + t^{\frac{D}{2}-s} \right) \frac{dt}{t}  -   \frac{D}{2} \frac{1}{s\left( \frac{D}{2} - s  \right) }\,  \label{equ:conti} 
   \end{align} 
   where $\psi_D(t) = \theta(t)^D - 1 $.  The integrals over $[1,\infty)$ are entire in $s$, since $\psi_D(t)$ decays exponentially. Multiplying by $s(s-D/2)$ gives an entire function $\xi_D$. More explicitly,
% Unreferenced equation label (inactive): \label{equ:xi_cont}
\begin{align}
 \xi_D(s)&=\frac D2+s\left(s-\frac D2\right)
 \int_1^\infty\psi_D(t)\left(t^s+t^{D/2-s}\right)\frac{dt}{t}, \nonumber
\\
 \zeta_D(s)&=\frac{\pi^s\xi_D(s)}{(s-D/2)\Gamma(s+1)}. \nonumber
\end{align}
Thus $\zeta_D$ is meromorphic on $\CC$, with its only pole at $s=D/2$; the apparent singularity at $s=0$ is removable. 
   The continued expression is unchanged under $s\mapsto D/2-s$. Hence 
   \begin{align}
   	  \pi^{-\left(  \frac{D}{2} - s\right)}     \Gamma\left(  \frac{D}{2} - s\right)   \zeta_D\left(  \frac{D}{2} - s\right) = \pi^{- s } \Gamma(s) \zeta_D(s ), \nonumber
\end{align}
   equivalently, $\xi_D\left( \frac{D}{2} - s \right) = \xi_D(s)$. 
   
   We next estimate $\zeta_D(s)$ for large $\sigma$.
   \begin{lemma}[The bound for large $\sigma$] \label{lemma:bound_sigma}
   	Fix $A_0 > D /2 + 1$. Then, for $\sigma\ge A_0$,
   	\begin{align}
   		\zeta_D(s) = 2 D + O_{D,A_0}(2^{-\sigma}). \nonumber
\end{align}
   \end{lemma}
  \begin{proof}
  
   Define
   \begin{align}
       \Theta(q) := \sum_{m \in \ZZ } q^{m^2 }, \nonumber
\end{align} 
    then $\theta(t)=\Theta(e^{-\pi t})$. Jacobi's product formula~\cite[Eq.~20.5.3]{DLMF} gives
\[
 \Theta(q)=\prod_{n=1}^{\infty}(1-q^{2n})(1+q^{2n-1})^2,\qquad |q|<1.
\]
Every factor is nonzero in the disk. On each smaller closed disk, the sum of the absolute deviations of the factors from $1$ converges uniformly. Thus the product converges to a nonzero holomorphic function there. The following bound also shows its finiteness:
    \begin{align}
    	\log |\Theta (q)| & = \log \left|      \prod_{n\ge1}    (1 - q^{2n})   (1 + q^{2n -1})^2 \right| \nextline 
    	& \le \log \prod_{n\ge1} ( 1 +   |q|^{2n}   ) ( 1 + |q|^{2n - 1}) ^2 \nextline 
    	& = \sum_{n \ge 1} \left(  \log( 1 +    |q|^{2n}   ) + 2 \log( 1 + |q|^{2n - 1})  \right) \nextline 
    	& \le 2  \sum_{n \ge 1} \left(  |q|^{2n }  + 2 |q|^{2n - 1} \right)  < \infty \nonumber
\end{align}
    Thus $\Theta$ is finite and nonzero in $B(0,1)$. Since this disk is simply connected, its holomorphic logarithm, normalized to be zero at $q=0$, can be defined by 
    \begin{align}
    	\Log(\Theta(q)) := \int_{C_q} \frac{\Theta'(z)}{\Theta(z)} dz \nonumber
\end{align}
    where $C_q$ is any curve in $B(0,1)$ from $0$ to $q$. The integral is independent of the curve. The power $\Theta(q)^D:=e^{D\Log\Theta(q)}$ is therefore holomorphic in the disk and has the expansion 
    % Unreferenced equation label (inactive): \label{equ:Theta_Expand}
\begin{align}
    	\Theta(q)^D  = 1 + \sum_{n\ge1} r_D(n) q^n \nonumber
\end{align}
For $0\le q<1$, $\Theta(q)>0$, and the normalized logarithm is real. Thus this analytic power agrees with the positive real power used in the Mellin integral. 
    By Eq.~(\ref{equ:def_zeta_D}), termwise integration, initially for sufficiently large $\Rea s$, gives 
    \begin{align}
    	\zeta_D(s) = \sum_{n \ge 1} \frac{r_D(n)}{n^s}.  \label{equ:zeta_D_r_D}
    \end{align}
    The bound on $r_D(n)$ determines the domain of convergence of Eq. (\ref{equ:zeta_D_r_D}).   Since $D$ is real, $|e^{D\Log\Theta(q)}|=|\Theta(q)|^D\le\Theta(r)^D$ on $|q|=r<1$. Cauchy's coefficient estimate therefore gives 
    \begin{align}
    	|r_D(n)| \le r^{-n} \Theta(r)^D \nonumber
\end{align}
    Letting $r = e^{-1/n}$ we have 
    \begin{align}
    	|r_D(n)|  &\le e  \Theta(e^{-1/n}  )^D  \nextline 
    	&= e \left( 1 + 2 \sum_{m\ge 1}     e^{-m^2/n }    \right)^D  \nextline 
    	 &\le  e \left( 1 + 2 \int_0^\infty e^{-v^2 / n } dv \right)^D   \nextline 
    	 & = e ( 1 + \sqrt{\pi n })^D   \ll_D  n^{D/2 }. \nonumber
\end{align}
This bound justifies the termwise integration used above: for $\sigma>D/2+1$,
\[
 \sum_{n\ge1}|r_D(n)|\int_0^\infty
 e^{-\pi nt}t^{\sigma-1}\,dt
 =\pi^{-\sigma}\Gamma(\sigma)
     \sum_{n\ge1}|r_D(n)|n^{-\sigma}<\infty.
\]
    
    Fix $A_0>D/2+1$. For $\sigma\ge A_0$, we have
    \begin{align}
    	\left| \sum_{n\ge 2} r_D(n)  n^{-s}  \right|  & \le \sum_{n\ge 2} | r_D(n ) |  n^{-\sigma }   \nextline 
    	& \le  2^{- (\sigma - A_0) } \sum_{n \ge 2} |r_D(n)| n^{-A_0}  \nextline 
    	& \le 2^{A_0 } 2^{-\sigma } C_D \sum_{n\ge2} n^{D/2 - A_0 } \ll_{D,A_0}2^{-\sigma} \nonumber
\end{align}
    
    Thus $\zeta_D(s)=r_D(1)+O_{D,A_0}(2^{-\sigma})$. The expansion $\Theta(q)^D = ( 1 + 2  q   + O(q^4) )^D = 1 + 2D q + O(q^2) $ gives $r_D(1)=2D$ and completes the proof. The same calculation gives $r_D(2)=2D(D-1)$, while $r_1(4)=2$. These facts will also be used below. The bound $|r_D(n)|\le24n^{D/2}$ for $n\ge2$ is also given by~\cite[Theorem~3.3(i)]{LR}; their coefficient $c_n(D)$ is our $r_D(n)$. 
        
  \end{proof}
    We obtain the following corollary.
    \begin{corollary} 
    	\label{coro:zeros_free} 
    	There exists $\Delta_D>0$ such that $\xi_D(s)$ has no zeros when $|\Rea s|>\Delta_D$. On any compact dimension interval $K$, the zeros of $H_D$ lie in a common strip $|\Ima z|\le\Delta_K$. 
    \end{corollary}
    The proof of Lemma~\ref{lemma:bound_sigma} also gives a uniform version. For $K=[D_-,D_+]\subset(0,\infty)$,
\[
 |r_D(n)|\ll_K n^{D_+/2},\qquad
 \zeta_D(s)=2D+O_{K,A_0}(2^{-\sigma}),\qquad \sigma\ge A_0>D_+/2+1.
\]
The first bound follows by using $D_+$ in the previous estimate; the second follows from the same tail sum with this fixed $A_0$.
\begin{proof}[Proof of Corollary~\ref{coro:zeros_free}]
Choose $A>A_0$ so large that $|\zeta_D(s)-2D|<D_-$ for $\Rea s\ge A$, uniformly for $D\in K$. Then $\zeta_D$ and $\gamma_D$ are nonzero there. The functional equation gives the same conclusion for $\Rea s\le D/2-A$. Consequently,
\[
 \xi_D(s)=0\quad\Longrightarrow\quad D/2-A\le\Rea s\le A.
\]
This implies the first assertion, for example with $\Delta_D=A$. Under $s=D/4+\im z$, it also gives
% Unreferenced equation label (inactive): \label{equ:global_strip_zero}
\begin{align}
 H_D(z)=0\quad\Longrightarrow\quad
 |\Ima z|\le A-\frac{D_-}{4}=:\Delta_K. \nonumber
\end{align}
\end{proof}

  For bounds on $\zeta_D(s)$ in fixed vertical strips, we use the following lemma. 
  \begin{lemma}[Polynomial bounds in vertical strips ]\label{lemma:zeta_vs} 
  	 For compact intervals $J\subset\RR$ and $K\subset(0,\infty)$, there is an $N$ such that $\zeta_D(\sigma+\im\tau)\ll_{K,J}(1+|\tau|)^N$ uniformly for $D\in K$, $\sigma\in J$, and $|\tau|\ge1$. 
  \end{lemma}

  \begin{proof}
  	  The only pole of $\zeta_D$ is at $s=D/2$, so the function 
  	  \begin{align}
  	  	W_D(s)   = \left(  s - \frac{D}{2}  \right) \zeta_D(s )  = \pi^s \xi_D(s) / \Gamma(s + 1) \nonumber
\end{align}
 	  is entire. By Eq.~(\ref{equ:conti}), we have
  	  \begin{align}
  	  	  \xi_D(s ) =   \frac{D}{2}  + s  \left( s -  \frac{D}{2} \right)     \int_1^\infty \psi_D(t) \left( t^{s} + t^{\frac{D}{2}-s} \right) \frac{dt}{t} \nonumber
\end{align} 
  	  so 
  	  \begin{align}
  	  	|  \xi_D (s) | &\le  \frac{D}{2} +  \left| s  \left( s -  \frac{D}{2} \right) \right| \int_1^\infty |\psi_D(t) | \left( t^\sigma + t^{D/2 - \sigma }     \right) \frac{dt}{t} \nextline 
  	  	& \le \frac{D}{2} + C_{K,J} \left|s\left(s-\frac D2\right)\right| \nonumber
\end{align}
  	  
  	  Thus $\xi_D(s)\ll_{K,J}(1+|\tau|)^2$ uniformly in the fixed strip. By Stirling's formula~\cite[Eq.~5.11.9]{DLMF}  \[
  	  |\Gamma(\sigma+1+\im \tau )|
  	  \asymp_J
  	  |\tau |^{\sigma+1/2}e^{-\pi|\tau |/2},
  	  \qquad |\tau |\ge1.
  	  \]
  	  We get  
  	  \begin{align}
  	  	|W_D(\sigma + \im \tau ) | \ll_{K,J}  |\tau|^{3/2 - \sigma } e^{\pi |\tau| / 2 } \le  C ( 1 + |\tau| )^N e^{\pi |\tau| / 2} \nonumber
\end{align}
  	  where one may take an integer $N\ge\max(0,3/2-\inf J)$. 
  	  
  	  This gives a preliminary upper bound for $W_D$. We refine it by applying the maximum modulus principle on finite rectangles. 
  	  
  	  Consider the strip $T_R := \{s\in\CC:-R\le\Rea s\le R\}  ,  R \ge A_0 + 1,\quad J\subset(-R,R)$ with $A_0$ defined in Lemma  \ref{lemma:bound_sigma}.  We consider the bound on $W_D$ on the boundary of $T_R$.  For $\Re s = R$,  we have $\zeta_D(s)=2D+O_K(2^{-\sigma})$ by Lemma \ref{lemma:bound_sigma}. For $\Re s = - R$, we use the functional equation 
  	  \[ 
  	       \zeta_D(s ) = \pi^{2 s - D /2 } \frac{\Gamma( D/2 - s)}{\Gamma (s )} \zeta_D( D / 2  - s )
  	  \]
  	  by Stirling's formula, we have 
  	  \begin{align}
  	  	|\zeta_D( \sigma + \im \tau )  |  \ll  | \tau | ^{ D/ 2  + 2 R  }   \ll    |\tau|^{ D_+ /2 + 2 R    } \nonumber
\end{align}
  	  Now consider the function 
  	  \begin{align}
  	  	    f_\delta(s) := e^{\delta s^2 } \frac{W_D(s) }{(s + b_0)^N} \nonumber
\end{align}
  	  with $\delta>0$, $b_0>R+1$, and a sufficiently large integer $N$. On the right boundary, $W_D$ grows at most linearly in $|\tau|$; on the left boundary, the preceding estimate gives growth at most $(1+|\tau|)^{D_+/2+2R+1}$. The portions with bounded $|\tau|$ are uniformly bounded because $W_D$ is entire and continuous in $D$. We may therefore choose $N$ so that
\[
 \left|\frac{W_D(s)}{(s+b_0)^N}\right|\le C
 \qquad(\Rea s=\pm R)
\]
with $C$ independent of $D$.

Apply the maximum modulus principle to $f_\delta$ on the finite rectangle $-R\le\Rea s\le R$, $|\Ima s|\le Y$. On its vertical sides,
\[
 |f_\delta(s)|\le C e^{\delta R^2}.
\]
On its horizontal sides, the preliminary exponential growth bound gives
\[
 |f_\delta(s)|\le C(1+Y)^{N_0}
             e^{\pi Y/2+\delta R^2-\delta Y^2}\longrightarrow0
 \qquad(Y\to\infty),
\]
for fixed $\delta>0$. Thus, after letting $Y\to\infty$,
\[
 |e^{\delta s^2}W_D(s)/(s+b_0)^N|
 \le C e^{\delta R^2}\qquad(s\in T_R).
\]
Let $\delta\downarrow0$ at each fixed $s$. We obtain
\begin{align}
 |W_D(s)|\le C|s+b_0|^N. \nonumber
\end{align}
Finally, $|s-D/2|\ge|\tau|\ge1$ in the stated range, so division by $s-D/2$ gives the required polynomial bound for $\zeta_D$. This completes the proof.
  \end{proof}

 \section{The completed  function \texorpdfstring{$H_{D,t}(z)$}{H(D,t)}} 
 
Since $H_D(z)  = \xi_D( D /4 + \im z )$, we have 
 \begin{align}
 	H_D(z)
 	& = \frac{D}{2}  - \left( \frac{D^2}{16} + z^2 \right) \int_1^\infty \psi_D(t) 
 	( t^{\im z } + t^{-\im z } ) t^{\frac{D}{4} - 1} dt \nextline 
 	& =  \frac{D}{2}  - 2 \left( \frac{D^2}{16} + z^2 \right) \int_1^\infty \psi_D(t) 
 	\cos(z \log t)  t^{\frac{D}{4} - 1} dt \nextline 
 	& =  \frac{D}{2}  - 2 \left( \frac{D^2}{16} + z^2 \right) I(z),  \label{equ:HI}
 \end{align}
 where $I(z)$ can be integrated by parts as follows. We first assume $z\ne0$; the final identity then extends to $z=0$ by analyticity. 
\begin{align}
	I (z) &= \int_1^\infty \psi_D(t) \cos(z  \log t)  t^{\frac{D}{4} - 1} dt \nextline 
	& = - \frac{1}{z  }\int_1^\infty \left[ \psi_D(t)  t^{\frac{D}{4} } \right]' \sin(z  \log t) dt \nextline 
	& = \frac{1}{z ^2} \int_1^\infty \left[ \psi_D(t)  t^{\frac{D}{4} } \right]' t \  d\cos(z  \log t) \nextline 
	& = \frac{1}{z ^2}\left.  \left[ \psi_D(t)  t^{\frac{D}{4} } \right]' t \cos(z  \log t) \right|^\infty_1 
	- \frac{1}{z ^2} \int_1^\infty \left\{ \left[ \psi_D(t)  t^{\frac{D}{4} } \right]' t \right\}'  \  \cos(z  \log t) dt \nextline 
	& =  \frac{1}{z^2} \left\{ - \psi_D'(1)  - \frac{D}{4} \psi_D(1) - \int_1^\infty  
	\left( \psi_D'' t^{\frac{D}{4} + 1} + (\frac{D}{2} + 1) \psi_D' t^{\frac{D}{4}} \right) \cos(z  \log t) dt  
	-  \frac{D^2}{16} I  \right\} \nonumber
\end{align}  
 or 
 \begin{align}
    \left( \frac{D^2}{16} + z^2 \right) I (z)  =  - \psi_D'(1)  - \frac{D}{4} \psi_D(1) - \int_1^\infty  
    \left( \psi_D'' t^{\frac{D}{4} + 1} + (\frac{D}{2} + 1) \psi_D' t^{\frac{D}{4}} \right) \cos(z  \log t) dt \nonumber
\end{align}
 Substituting this identity into Eq.~(\ref{equ:HI}), we have 
\begin{align}
	H_D(z) = \frac{D}{2}  + 2\psi_D '(1) + \frac{D}{2} \psi_D(1) + 2 \int_1^\infty  
	\left( \psi_D'' t^{\frac{D}{4} + 1} + (\frac{D}{2} + 1) \psi_D' t^{\frac{D}{4}} \right) \cos(z  \log t) dt . \nonumber
\end{align}

Differentiating the consequence $1+\psi_D(t)=t^{-D/2}(1+\psi_D(t^{-1}))$ of the modular identity, we obtain 
\begin{align}
	\psi_D'(t) = -\frac{D}{2} t^{-\frac{D}{2}-1} \psi_D(t^{-1}) -  t^{-\frac{D}{2}-2} \psi_D'(t^{-1}) - \frac{D}{2} t^{-\frac{D}{2} - 1} \nonumber
\end{align}
Setting $t=1$, we obtain 
\begin{align}
	2\psi_D'(1) + \frac{D}{2} \psi_D(1) + \frac{D}{2} = 0 \nonumber
\end{align}
so 
\begin{align}
	H_D(z) &= 2 \int_1^\infty  
	\left( \psi_D'' t^{\frac{D}{4} + 1} + (\frac{D}{2} + 1) \psi_D' t^{\frac{D}{4}} \right) \cos(z  \log t) dt  \nextline 
	&=  2 \int_{1}^{\infty } \Phi_D(t) \cos(z \log t) dt \nextline 
	& =  \int_{0 }^{\infty } \Phi_D(t) \cos(z \log t) dt  \nextline 
	& = \int_{-\infty}^{\infty } \Phi_D( e^u ) e^u   \cos( z u )  du \nextline 
	& =  \int_\RR K_D(u ) e^{\im z u } du \nonumber
\end{align}
where we have defined 
\begin{align}
		\Phi_D(t)& := \psi_D''(t)  t^{\frac{D}{4} + 1} + \left(\frac{D}{2} + 1\right) \psi_D'(t)  t^{\frac{D}{4}} \nextline 
		& =  \left[ \psi_D'(t)  t^{\frac{D}{2} + 1} \right]' t^{-\frac{D}{4}} \nextline 
		K_D(u) & = \Phi_D(e^u ) e^u \nonumber
\end{align}
Here we used the identity $t^{-1}\Phi_D(t^{-1})=t\Phi_D(t)$(and equivalently, $K_D(u ) = K_D(-u)$), which follows from the modular identity. To see the evenness directly, let
\[
 G_D(u)=e^{Du/4}\theta(e^u)^D.
\]
The modular identity gives $G_D(-u)=G_D(u)$, while direct differentiation gives
\[
 K_D(u)=\left(\partial_u^2-\frac{D^2}{16}\right)G_D(u).
\]
Thus $K_D$ is even, which is equivalent to the stated identity for $\Phi_D$.
Taking the first exponential in the theta function, we get, when $|u| \rightarrow \infty $, 
\begin{align}
	K_D(u )  = 2D\pi^2 e^{(\frac D4+2)|u|-\pi e^{|u|}}
	\bigl(1+O_K(e^{-|u|})\bigr). \label{equ:est_K_D}
\end{align}
For completeness, the differentiated first-term calculation is
\begin{align}
 \theta(e^u)^D
 &=1+2D e^{-\pi e^u}+O_K(e^{-2\pi e^u}), \nonumber
\\
 \frac{d}{du}\theta(e^u)^D
 &=-2D\pi e^u e^{-\pi e^u}+O_K(e^u e^{-2\pi e^u}), \nonumber
\\
 \frac{d^2}{du^2}\theta(e^u)^D
 &=2D(\pi^2e^{2u}-\pi e^u)e^{-\pi e^u}
      +O_K(e^{2u}e^{-2\pi e^u}). \nonumber
\end{align}
Substituting these expressions into
$K_D(u)=e^{Du/4}[(d^2/du^2)\theta(e^u)^D+(D/2)(d/du)\theta(e^u)^D]$
proves Eq.~(\ref{equ:est_K_D}) for $u\to+\infty$; evenness gives the other direction.
Thus the kernel decays double exponentially.  Thus, the de Bruijn--Newman function 
 \begin{align}
 	H_{D, t} (z) := \int_\RR K_D(u) e^{\im  z u + t u^2 } d u \nonumber
\end{align}
 is defined by an absolutely convergent integral for every real $t$, locally uniformly for complex $z$. More generally, for $D\in K$, $|t|\le M_0$, and $|\Ima z|\le Y_0$, the integrand and its derivatives are controlled by a constant times
\[
 (1+|u|)^N
 \exp\left(M_0u^2+(Y_0+2+D_+/4)|u|-\pi e^{|u|}\right),
\]
which is integrable. This also proves that $H_{D,t}$ is entire in $(t,z)$ and depends continuously on $D$, uniformly on compact sets. For real $D,t$, it is real entire and even in $z$. It is not identically zero, by Fourier uniqueness and Eq.~(\ref{equ:est_K_D}). 
 $H_{D,t}(z)$ satisfies the  backward heat equation
 \begin{align}
 	\partial_t H_{D, t}(z) = - \partial^2_z H_{D, t} (z) \nonumber
\end{align} 
 Thus the function $t\mapsto H_{D,-t}$ satisfies the forward heat equation.

 We define the corresponding $\xi_{D,t}$ by 
 \begin{align}
 	\xi_{D, t}(s ) = H_{D, t}   \lb  - \im \lb s -  \frac{D}{4} \lk \lk = \int_\RR K_D(u) e^{ (s - D/4 ) u + tu^2 } du \label{equ:def_xiDt}
 \end{align}
 
 For $t>0$, insert $e^{- \thist u^2}=(4\pi\thist)^{-1/2}\int_\RR e^{-v^2/(4\thist)+\im uv}\,dv$. The double integral is absolutely convergent by the kernel bound, so Fubini gives 
 \begin{align}
 	\xi_{D,-\thist}(s) & = \frac{1}{\sqrt{4\pi\thist}}\int_\RR  e^{- \frac{v^2}{4\thist }}  \xi_D(s + \im v ) dv \nextline 
 	& = \frac{1}{\im \sqrt{4\pi \thist }} \int_{A - \im \infty } ^{A + \im \infty } \xi_D(z ) e^{ \frac{(s - z)^2 }{  4 \thist }  } d z \nonumber
\end{align} 
 The change of variable $z=s+\im v$ first gives this formula on $\Rea z=\Rea s$. To move the line to any real $A$, use a rectangle joining the two vertical lines. On a horizontal edge at height $Y$,
\[
 \left|e^{(s-z)^2/(4t)}\right|
 =e^{((\Rea s-\Rea z)^2-(\Ima s-Y)^2)/(4t)}.
\]
The bound $|\xi_D(z)|\le C(1+|Y|)^2$ on the fixed-width strip shows that both horizontal integrals tend to zero as $Y\to\pm\infty$. Thus the displayed contour identity holds for every real $A$.
In the following sections $t>0$: we call $H_{D,t}$ and $\xi_{D,t}$ the positive-time functions, and $H_{D,-t}$ and $\xi_{D,-t}$ the negative-time functions. 
 
 \section{Negative time behavior} 
 For the negative-time function $\xi_{D,-t}$ we obtain the following lemma:  
 \begin{lemma} \label{lemma:app_Fk}
 	 Let \(w=x+\im y\) with \(x\) in a fixed compact interval \(J\).
 	 Take the principal logarithm for \(y>0\). 
 	 As \(y\to+\infty\), 
 	 % Unreferenced equation label (inactive): \label{eq:negative}
\begin{align}
 	 	G(w):= \frac{\xi_{D,-\thist}\bigl(w+2\thist\Log(w/\pi)\bigr)}
 	 	{\gamma_D(w)e^{\thist\Log^2(w/\pi)}}
 	 	=F_{D,\thist}(w)+O(y^{-1}) \nonumber
\end{align}
 	 where $t>0$ and $F_{D,\thist}$ is defined in Eq.~(\ref{equ:def_FDk}). The error is uniform for $D$ and $t$ in compact subintervals of $(0,\infty)$ and for $x\in J$. This estimate follows the contour method of~\cite[Theorem~4 and Sections~4--5]{Dobner}; the details for the present family are given below. 
 \end{lemma}
 \newcommand{\Lw }{\Log(w / \pi )}
 \begin{proof}
 	Choose $A>\max\{A_0,\sup J+1,2,D_+/2+1\}$ and let $s=w+2t\Log(w/\pi)$. Expanding the square gives 
 	\[ 
 	    \frac{(s-z)^2 }{4 \thist } =   \frac{( 2 \thist  \Lw   - (z - w ) )^2 }{ 4 \thist }   =  \thist (\Lw )^2  - ( z - w) \Lw  + \frac{(z - w)^2 }{4 \thist } 
 	\] 
 	we have 
 	\[ 
 	    \xi_{D, -\thist} ( w + 2 \thist \Lw ) = \frac{e^{\thist (\Lw )^2 } }{\im \sqrt{4\pi \thist }} \int_{A - \im \infty }^{A + \im \infty }  \xi_D(z)  e^{- (z - w ) \Lw } e^{\frac{(z - w)^2}{4 \thist } }  dz 
 	\]
 	Dividing by the normalization factor and using $\xi_D(z)=\gamma_D(z)\zeta_D(z)$, we obtain 
 	\begin{align}
 		\frac{ \xi_{D, -\thist}  ( w + 2 \thist \Lw ) }
 		{  \gamma_D (w) e^{ \thist (\Lw )^2 }  } = 
 		\frac{1}{\im \sqrt{4\pi \thist }} \int_{ A -\im \infty } ^{A + \im \infty }  \zeta_D(z  )  e^{\frac{(z-w )^2 }{4 \thist }}  R_w(z)  dz := I_\gamma (w ) \nonumber
\end{align}
 	with 
 	\begin{align}
 		R_w( z ) = \frac{ \gamma_D(  z )   }{ \gamma_D(w) e^{ (z - w ) \Lw }} \nonumber
\end{align}
 	
 	Write $w=x+\im y$ and $z=A+\im u$. Consider the integral 
 	\begin{align}
 		I_0 (w ) &=  \frac{1}{\im \sqrt{4\pi \thist }}     
 		\int_{ A -\im \infty } ^{A + \im \infty }  \zeta_D( z    )  e^{\frac{ (z - w )^2 }{4 \thist }}  dz \nextline 
 		&=  \frac{1}{ \sqrt{4\pi \thist }}     
 		\int_ \RR \sum_{n\ge1} r_D(n)n^{-A}  e^{- \im  u  \log n } 
 		e^{\frac{ (A - x  + \im ( u  - y )     )^2 }{4 \thist }}  du \nonumber
\end{align}
 	where $v=u-y$, so $z-w=A-x+\im v$. In particular, the centered variable $v$ is not the original height $u$. 
 	Since 
 	\begin{align}
 		 |I_0(w)| \le \frac{1}{  \sqrt{4\pi \thist }}  \sum_{n \ge 1} |r_D(n)| n^{-  A  }  e^{ (A - x)^2/(4\thist ) } \int_\RR e^{-(u-y)^2 /(4\thist )} du < \infty, \nonumber
\end{align}
 	the integral and sum in $I_0$ may therefore be exchanged. For each term, put $d=A-x$ and use $u=y+v$. Then
\begin{align}
 &\frac{n^{-A-\im y}}{\sqrt{4\pi t}}
 \int_\RR e^{-\im v\log n+(d+\im v)^2/(4t)}\,dv \nextline
 &\quad=n^{-A-\im y}e^{d^2/(4t)}
       e^{-t(d/(2t)-\log n)^2}\nextline
 &\quad=n^{-A-\im y}e^{d\log n-t(\log n)^2}
       =n^{-w}e^{-t(\log n)^2}. \nonumber
\end{align}
Summing these identities gives 
 	\begin{align}
 		I_0(w) =    \sum_{n \ge 1} r_D(n )    \frac{e^{ - \thist ( \ln n )^2 }}{  n^w    } = F_{D,\thist}(w) \nonumber
\end{align} 
 	Now we will prove 
 	\begin{align}
 		I_\gamma(w) - I_0(w ) = O(y^{-1}) \nonumber
\end{align}
 	
 	To estimate $R_w(z)$ for large $y$, split the difference $I_\gamma-I_0$ into $|u-y|\le y^{1/4}$ and its complement.

 	For $|u - y |< y^{1/4}$ consider $f(r):=\log\gamma_D(w+r(z-w))$, $0\le r\le1$, using a holomorphic logarithm on a neighborhood of this segment. The segment has imaginary part at least $y/2$ for large $y$, so $\gamma_D$ has no zeros or poles there and this logarithm exists. We have $f(0)=\log\gamma_D(w)$ and $f(1)=\log\gamma_D(z)$, hence 
 	\begin{align}
 		R_w(z) 
 		& = e^{f(1) - f(0) - (z - w) \Lw } \nextline 
 		& = e^{ \int_0^1  f'(r) dr  - (z - w )\Lw  } \nextline 
 		& = e^{ \int_0^1  [f'(r)   - (z - w )\Lw ] dr  } \nextline 
 		& = e^{\int_0^1  A(r) dr } \nonumber
\end{align}
 	$A(r)$ is given and estimated as follows, using Stirling's logarithmic derivative~\cite[Eq.~5.11.2]{DLMF}: 
 	\begin{align}
 		A(r)  &  =  (z-w) \left[ 
 		 \frac{\gamma_D'   }{   \gamma_D  }(w + r ( z -w))   - \Lw 
 		\right] \nextline 
 		& =   (z -w) \left[ \Log \frac{w + r ( z -w)}{\pi }   -  \Log\frac{w}{\pi } +  O(y^{-1}) \right]  \nextline 
 		& =  (z - w ) \left[ \int_0^r  \frac{(z - w) }{w + \rho ( z - w)} d\rho  +  O(y^{-1}) \right] \nonumber
\end{align}
 	since  $|w + r(z - w) | \ge y/2 $ for large enough $y$,  we have 
 	\begin{align}
 		| A(r) |  \le  \frac{2 r |z-w|^2 }{y} + \frac{C |z- w| }{y} \nonumber
\end{align}
 	Using $|e^z-1|\le |z|e^{|z|}$, we have 
 	% Unreferenced equation label (inactive): \label{equ:Rwm1}
\begin{align}
 		|R_w(z)   - 1| &\le   \left| \int_0^1   A(r)  dr \right|  \exp\left\{  \left| \int_0^1  A(r)  dr \right|    \right\}\nextline 
 		& \le \left( \int_0^1 |A(r)| dr \right) \exp\left\{   \int_0^1  |A(r)|  dr    \right\} \nextline 
 		& \le  \left(\frac{|z-w|^2}{y}+\frac{C|z-w|}{y}\right)
       \exp\left\{\frac{|z-w|^2}{y}+\frac{C|z-w|}{y}\right\}\nextline
        &\le \frac{C(1+|u-y|^2)}{y}. \nonumber
\end{align}
 	
     Here $|z-w|^2=(A-x)^2+|u-y|^2$, and the exponent in the previous line is $O(y^{-1/2})$ on the local range. Thus the exponential factor is uniformly bounded. The local error is not pointwise $O(y^{-1})$ on the whole growing interval; its Gaussian integral is estimated below, with $z=A+\im u$:
\begin{align}
 &\left|\int_{|u-y|\le y^{1/4}}
 \zeta_D(z)e^{(z-w)^2/(4t)}(R_w(z)-1)\,dz\right|\nextline
 &\quad\le\frac{C}{y}\int_{|u-y|\le y^{1/4}}
       (1+|u-y|^2)e^{((A-x)^2-(u-y)^2)/(4t)}\,du\nextline
 &\quad\le\frac{C'}{y}\int_\RR(1+v^2)e^{-v^2/(4t)}\,dv
       =O(y^{-1}). \nonumber
\end{align}
The last integral is finite, uniformly for $t$ in a compact positive interval.

Now consider the tail $|u-y|>y^{1/4}$. By Stirling's formula~\cite[Eq.~5.11.9]{DLMF}, with bounded heights covered by continuity on $\Rea z=A$, we have 
     \begin{align}
     	|R_w(z)|   &  \le C (1 + |u| )^{A + 3/2  } e^{-\pi |u| /2 }  y^{-x-  3/2} e^{\pi y / 2} \left|e^{-( z - w) \Lw } \right| \nextline 
     	 & =    C (1 + |u| )^{A + 3/2  }  y^{-x-  3/2} e^{\pi y / 2 -\pi |u| /2 +  (u - y) \arg w}  (|w|/\pi)^{-(A-x)} \nonumber
\end{align}
     By using 
     \begin{align}
     	y^{-x -3/2 } ( |w| / \pi ) ^{-(A -x)} &= \pi^{A -x} y^{- A - 3/2 } \left( \frac{|w|}{y} \right)^{-(A - x)} \nextline 
     	& \le  C y^{- A - 3/2 }, \nextline 
     	\frac{1 + |u| }{y } \le \frac{1 + y + |u - y| }{y }&  \le 2 ( 1 + |u - y| ), \nextline 
     	y - |u| \le |u - y| \nonumber
\end{align}
     and 
     \begin{align}
     	0< \arg w < \pi \nonumber
\end{align}
     for $y\ge 1$, we get the estimate 
     \begin{align}
     	|R_w(z)| \le C ( 1 + |u -y| )^{A+ 3/2} e^{3\pi |u - y | /2 } \nonumber
\end{align}
     Since $\zeta_D $ is bounded for large $A$, we have 
     \begin{align} 
     		& \left| \int_{|u - y| > y^{1/4}  }
     		 \zeta_D(z) e^{\frac{(z - w)^2 }{4\thist } } (R_w (z ) -1 ) dz 
     		  \right|  \nextline
     	     	&\le C \int_{|u - y | > y^{1/4}   }   \left| e^{ \frac{(z - w)^2 }{4\thist }    }  \right| ( |R_w(z)|  + 1 ) du  \nextline 
     	     	& \le C'   e^{  \frac{(A - x)^2  }{4\thist }   }   \int_{ |u - y | > y^{1/4 }} ( 1 + |u - y| ^ {A + \frac{3}{2}})e^{ - \frac{ (u - y)^2 }{ 4 \thist }  + \frac{3}{2} \pi |u - y| } du \nextline 
                 & \text{(absorbing the polynomial and linear exponential)}\nextline  
     	     	& \le C'' \int_{|u - y | > y^{1/4}   } e^{ \frac{- (u - y)^2 }{8 \thist }} du \nextline 
     	     	& \le C'' \int_{ |u - y | > y^{1/4 }}  e^{  \frac{- ( u - y)^2 }{16 \thist }} e^{  \frac{- ( u - y)^2 }{16 \thist }} du \nextline 
     	     	&  \le C''  e^{ - \frac{y^{1/2}}{16\thist }} \int_{ |u - y | > y^{1/4 }} e^{  \frac{- ( u - y)^2 }{16 \thist }} du \nextline 
     	     	& \le C''  e^{ - \frac{y^{1/2}}{16\thist }} \int_{  \RR } e^{  \frac{- ( u - y)^2 }{16 \thist }} du \nextline  
     	     	& \le C''' e^{ - \frac{y^{1/2}}{16\thist }} \label{equ:tail}
     \end{align}
     
     Combining the integrated local bound above with Eq.~(\ref{equ:tail}), we obtain 
     \begin{align}
     	\left|\int_{A-\im\infty}^{A+\im\infty}
        \zeta_D(z)e^{(z-w)^2/(4t)}(R_w(z)-1)\,dz 
     	\right|  = O(y^{-1}) \nonumber
\end{align}
     This completes the proof. 
 \end{proof}
 
Lemma~\ref{lemma:app_Fk}, together with Rouch\'e's theorem, will transfer high zeros of $F_{D,t}$ to zeros of $\xi_{D,-t}$ with large real part. We first prove the required properties of $F_{D,t}$.

\begin{lemma}\label{lemma:FDk_zeros}
		For $\thist > 0$, $F_{D, \thist} $ 
	\begin{enumerate}
		\item is entire ;
		\item has at least one zero; 
		\item has arbitrarily large vertical return shifts, in the following sense: for each bounded vertical strip $S_{\alpha, \beta } := \{   w \in \CC : \alpha \le \Re w \le \beta     \}, \alpha < \beta $ and every $\epsilon>0$ and $T>0$, there is a $\tau>T$ such that  
		\begin{align}
			\sup_{w\in S_{\alpha,\beta}}\left|F_{D,\thist} (w  + \im \tau )  - F_{D, \thist } (w ) \right| < \epsilon \nonumber
\end{align}
		on that strip. 
	\end{enumerate}
\end{lemma}
\begin{proof}
	1. We first prove that $F_{D,\thist}$ is entire. For any $w$ in the closed disk $\bar B(0, R)$ we have 
	\begin{align}
		|n^{-w} |  = n^{- \Re w } \le n^R \nonumber
\end{align}
	and by the bound $|r_D(n)|\le C_D n^{D/2}$  we have 
	\begin{align}
		\left|    r_D(n) e^{- \thist (\log n)^2 } n^{-w}  \right|  & \le 
		C_D n^{D/2 +R } e^{- \thist  (\log n)^2 } \nextline 
		& = C_D  
		n^{-2}
		\exp\!\left[
		-\thist(\log n)^2+
		\left(\frac D2+R+2\right)\log n
		\right]\nextline 
	    &=C_D  n^{-2}  \exp \left[
	    -\thist\left(
	    \log n-\frac{D/2+R+2}{2\thist}
	    \right)^2
	    +\frac{(D/2+R+2)^2}{4\thist}
	    \right] \nextline 
	    & \le C_D n^{-2}  \exp \left[
	         \frac{(D/2 + R +2)^2 }{4\thist }
	    \right]  \label{equ:FDk_est}
	\end{align}
	Since $\sum_{n\ge1}n^{-2}<\infty$, the Weierstrass M-test gives absolute and uniform convergence of the series on $\overline{B(0,R)}$. Since $R$ is arbitrary, $F_{D,t}$ is entire.  Equation~(\ref{equ:FDk_est}) also gives 
	\begin{align}
		\max_{|w|\le R} \left| F_{D, \thist } (w) \right|   \le C e^{\frac{(D/2 + R +2)^2  }{4\thist }}  \le e^{C' (1 + R)^2 } \label{equ:FDk_est2}
	\end{align}
	2. To prove that $F_{D,t}$ has a zero, we first establish two bounds. For $x\ge0$, we have 
	\begin{align}
		\left| F_{D, \thist } (x + \im y ) - 2 D \right|  \le \sum_{n\ge 2} |b_n| n^{-x} \le 2^{-x } \sum_{n \ge 2} |b_n| , \nonumber
\end{align}
	where $b_n := r_D(n) e^{ - \thist (\log n)^2 } $, by Eq.~(\ref{equ:FDk_est}) $\sum_{n \ge 2} |b_n| $ converges, so 
	\begin{align}
		F_{D, \thist }(x + \im y )  \rightarrow 2 D\ \ \  ( x \rightarrow + \infty ) \label{equ:FDk_bound}
	\end{align}
The preceding bound is independent of $y$, so the convergence is uniform in $y$.
	To prove that $F_{D, \thist } $ is not constant, let $n_0 > 1$ be the first index such that $b_{n_0 } \neq 0 $ after $b_1$\footnote{ such $n_0<\infty $ since $r_D(2)=2D(D-1)\ne0$ for $D\ne1$;  $r_1(4) = 2 \neq 0 $ for $D = 1$. }. Along the real axis, we have 
	\begin{align}
		F_{D,\thist}(x)-2D=b_{n_0} n_0^{ -x } + \sum_{n > n_0} b_n n^{-x } \nonumber
\end{align}
	so 
	\begin{align}
		n_0^x ( F_{D, \thist } (x ) - 2 D ) = b_{n_0 } + \sum_{n>n_0 } b_n \left( \frac{n_0 }{n}\right)^x  \rightarrow  b_{n_0 } \ \ \ (x \rightarrow \infty ) \nonumber
\end{align}
	So $F_{D, \thist }  (w) $ cannot be constant. 
	
	Now suppose that $F_{D,t}$ has no zeros on $\CC$. Hadamard's factorization theorem~\cite[Chapter~I, Section~10, Theorem~13]{Levin} (see also~\cite[Chapter~5, Theorem~5.1]{SS}) gives 
	\begin{align}
		F_{D, \thist } (w ) = e^{Q(w)} \nonumber
\end{align}
	with $Q(w)$ a  polynomial.  By Eq.~(\ref{equ:FDk_est2}) the degree of $Q(w)$ is no more than 2, we can set 
	\begin{align}
		Q(w ) = q_2  w^2 + q_1 w  + q_0 \nonumber
\end{align}
	If $q_2 \neq 0 $, one can always choose a $\theta \in ( - \pi /2 , \pi /2 ) $ such that 
	\begin{align}
		\Re (q_2 e^{2 \im \theta } ) > 0 \nonumber
\end{align} 
	along $w = re^{\im \theta }$ we have 
	\begin{align}
		 | F_{D, \thist } ( r e^{\im \theta }) | = e^{\Re Q ( r e^{\im \theta })} = e^{ r^2 \Re(q_2 e^{2 \im \theta }) + O(r)} \rightarrow + \infty \nonumber
\end{align}
	This contradicts Eq.~(\ref{equ:FDk_bound} )  so we have $q_2 = 0 $. Next, along the imaginary axis,
\[
 |F_{D,t}(\im y)|\le\sum_{n\ge1}|b_n|<\infty.
\]
If $Q(w)=q_1w+q_0$, then along $w=\im y$ we have 
	\begin{align}
		|F_{D, \thist }(\im y )| = e^{ \Re q_0  - y \im q_1 } \nonumber
\end{align} 
	If $\Ima q_1\ne0$, this expression tends to infinity in one of the directions $y\to+\infty$ or $y\to-\infty$, contradicting the preceding bound. Thus $q_1$ is real. Along the positive real axis, $q_1>0$ would give an infinite limit and $q_1<0$ would give zero. Both contradict the nonzero limit $2D$ in Eq.~(\ref{equ:FDk_bound}). Hence $q_1=0$. This would make $F_{D,t}$ constant, contrary to the earlier calculation. Therefore $F_{D,t}$ has a zero.

	3. The following direct recurrence argument is the property used in Dobner's application of Bohr's theorem~\cite[Theorem~5]{Dobner}. Since $w\in S_{\alpha,\beta}$, one has  $| n^{-w} | = n^{- \Re w } \le n^{- \alpha } $.  
	For every $N\in\NN$, 
	\begin{align}
		\left|  F_{D, \thist }(w + \im \tau ) - F_{D, \thist } (w )             \right| & \le 
		\sum_{n \le N } |b_n |  n^{-\alpha } \left| e^{- \im \tau \log n }  - 1 \right| + 2 \sum_{n > N} |b_n| n^{-\alpha } \nextline 
		& \le \left( \max_{1 \le n \le N}  | e^{-\im \tau \log n }  - 1| \right) B_N  + 2 \sum_{n > N} |b_n| n^{-\alpha }, \nonumber
\end{align} 
	with $  B_N := \sum_{n \le N } |b_n | n^{-\alpha } >0  $. 
	
	By Eq.~(\ref{equ:FDk_est}), for every $\epsilon>0$, there exists $N > 0 $(large enough) such that 
	\begin{align}
		2 \sum_{n > N} |b_n| n^{-\alpha }  < \frac{\epsilon}{2} \nonumber
\end{align}
	So if we can find  a $\tau$ such that 
	\begin{align}
	 \max_{1 \le n \le N}  | e^{-\im \tau \log n }  - 1|  < \frac{\epsilon}{2B_N }, \nonumber
\end{align} 
	then the required bound follows.  
	
	Let $\TT^N:=\bS^N$ be the product of $N$ unit circles, and consider the sequence $ U_k =  ( e^{-\im k \log 1 }, e^{- \im k \log 2 }, ... , e^{-\im k \log N }) \in \TT^N, k=1, 2, ... $. Since $\TT^N$ is compact,  one can find a convergent subsequence 
	\begin{align}
		U_{k_j } \rightarrow U_*   , \ \ k_j \rightarrow + \infty. \nonumber
\end{align} 
	The convergence is in the $\infty$-norm.  For every $\delta>0$, the convergent subsequence is Cauchy, so one can choose $j_0$ sufficiently large that 
	\begin{align}
		| e^{ - \im  k_j \log n } - e^{ -\im k_{j_0 } \log n   } |  = | e^{ - \im ( k_j - k_{j_0}    ) \log n } - 1| < \delta \nonumber
\end{align}
	holds for $k_j > k_{j_0} $ and $1 \le n \le N$. Letting $\delta = \epsilon / (2 B_N)$ and $\tau_j   = k_j  - k_{j_0 }\ \ , j > j_0 $ finishes the proof. 
\end{proof}
Note that in the proof, when $j\rightarrow + \infty$, $ \tau_j \rightarrow +\infty $.

To prove part~1 of Theorem~\ref{the:main}, we use de Bruijn's strip theorem~\cite[Theorems~10 and~13]{dB}, in the normalization stated by Newman~\cite[Theorem~1]{Newman}.
\begin{lemma}\label{lemma:bru-New}
	Let $f$ be a nonzero real even integrable function with $|f(u)|=O(e^{-|u|^\beta})$ for some $\beta>2$, and let $F(z)=\int_\RR f(u)e^{\im zu}\,du$. If all zeros of $F$ lie in $|\Ima z|\le\Delta$, then for every $t\ge0$, 
	\begin{align}
		F_t(z) = 0 \implies |\Im z | \le \sqrt{\max ( \Delta^2 - 2 t , 0 )}, \nonumber
\end{align}
	where 
	\[
	     F_t(z) := \int_{  \RR }   f(u) e^{\im z u + t u^2 } du. 
	\]
\end{lemma}
We can now prove the first part of the theorem. 
\paragraph{Proof of part 1 of Theorem \ref{the:main}}
\begin{proof} 
The kernel $e^{t_1u^2}K_D(u)$ satisfies the decay and symmetry conditions of Lemma~\ref{lemma:bru-New} for every fixed real $t_1$. Kernel positivity is not required.  
Let $M_D(t):=\sup(\{|\Ima z|:H_{D,t}(z)=0\}\cup\{0\})$. We prove that $M_D(t)$ is nonincreasing for $t\ge0$. Fix $t_2>t_1\ge0$. The zero-time strip from Corollary~\ref{coro:zeros_free}, followed by Lemma~\ref{lemma:bru-New}, gives $M_D(t_1)<\infty$. This finite-strip condition is needed in the following calculation.  For every $\epsilon>0$, all zeros at time $t_1$ lie in 
\[
   | \Im z | \le M_D(t_1) + \epsilon  
\]  
Set $f(u)=e^{t_1u^2}K_D(u)$. For $h>0$, Lemma~\ref{lemma:bru-New} gives   
\[ 
    |\Im z'|   \le \sqrt{\max\{(M_D(t_1)+\epsilon)^2-2h,0\}}, 
\]
where $z'$ is a zero of 
\[
    \int_\RR f(u)e^{\im uz+hu^2}\,du=H_{D,t_1+h}(z). 
\]
So   
\[
   M_{D }(t_1 +h ) \le \sqrt{ \max ( (M_{D}(t_1 ) + \epsilon)^2   - 2 h  , 0 )} . 
\]
Setting $h=t_2-t_1$, we get  
\begin{align}
	M_D(t_2 )^2  \le \max( (M_D(t_1) + \epsilon) ^2  - 2(t_2 - t_1 ), 0 ) \le (M_D(t_1)  +\epsilon)^2 \nonumber
\end{align}
Let $\epsilon\downarrow0$. By continuity of the maximum function,
\[
 M_D(t_2)^2\le\max\{M_D(t_1)^2-2(t_2-t_1),0\}
 \le M_D(t_1)^2.
\]
Both sides are nonnegative, so $M_D(t_2)\le M_D(t_1)$. This proves the claimed monotonicity. At time $\Delta_K^2/2$, the strip theorem gives $M_D(\Delta_K^2/2)=0$. More generally,
\begin{align}
 H_{D,t}(z)=0,\quad D\in K,\quad t\ge0
 \quad\Longrightarrow\quad
 |\Ima z|\le\sqrt{\max\{\Delta_K^2-2t,0\}}.\label{equ:global_strip}
\end{align}
Thus $S_D$ is nonempty. It is upward closed because we may restart the strip theorem with width zero at any time in $S_D$.

We now prove $\Lambda_D\ge0$ by showing that every negative-time function has nonreal zeros.
By point 2 of Lemma \ref{lemma:FDk_zeros}, we can take a zero $w_0$ of $F_{D, \thist }$. Denote 
\begin{align}
	M = \min_{w \in \partial B(w_0, r_0) } |F_{D, \thist } (w ) | > 0 \nonumber
\end{align} 
where $r_0$ is small enough such that $\partial B(w_0, r_0 )$ has no zero of $F_{D, \thist}$. By point 3 of Lemma \ref{lemma:FDk_zeros}, one can find a sequence $\tau_j\to+\infty$ such that 
\begin{align}
	| F_{D, \thist } ( w + \im \tau_j  ) - F_{D, \thist } (w ) | < \frac{M}{3} \ \ \ for \ \ \ w \in B(w_0, r_0 ) \nonumber
\end{align}
By Lemma~\ref{lemma:app_Fk}, uniformly on the fixed vertical strip containing the translated disks, 
\begin{align}
	G(w + \im \tau_j ) = F_{D, \thist } (w  + \im \tau_j ) + O ( (\Im (w + \im \tau_j ) )^{-1} ) \nonumber
\end{align} 
For $w\in B(w_0,r_0)$, $\Im (w +  \im \tau_j   ) > \Im w_0 - r_0  + \tau_j \rightarrow + \infty $ , so  one can always find a large enough $j_0 $ such that when $j>j_0$, $\tau_j$ defined in Lemma \ref{lemma:FDk_zeros} satisfies  
\begin{align}
	|G(w+\im\tau_j)-F_{D,\thist}(w+\im\tau_j)| < \frac{M}{3} \nonumber
\end{align}
On $\partial B(w_0,r_0)$ we have 
\begin{align}
	|G(w+\im\tau_j)-F_{D,\thist}(w)| & \le |G(w  + \im \tau_j) - F_{D,\thist}(w+\im\tau_j) |    + |F_{D, \thist }(w + \im \tau_j ) - F_{D, \thist } (w) | \nextline 
	& < \frac{2M }{3 } < | F_{D, \thist } (w )  | \nonumber
\end{align}
For large $j$, $G$ is holomorphic on the translated disk: the principal logarithm is holomorphic there, and the denominator $\gamma_D(w)e^{t\Log^2(w/\pi)}$ is holomorphic and nonzero. Rouch\'e's theorem~\cite[Chapter~3, Theorem~4.3]{SS} therefore applies, and 
$f(w):= G(w+\im \tau_j)$ has zeros in $B(w_0, r_0)$, 
i.e., $G(w)$ has zeros in $B(w_0+\im\tau_j,r_0)$. 
Choose a zero $w_j$ of $G$ in $B(w_0+\im\tau_j,r_0)$ and put
\[
 s_j=w_j+2t\Log(w_j/\pi).
\]
Then $\xi_{D,-t}(s_j)=0$. Since $\Rea w_j$ is bounded and $\Ima w_j\to+\infty$,
\begin{align}
 \Rea s_j&=\Rea w_j+2t\log(|w_j|/\pi)\longrightarrow+\infty, \nonumber
\\
 \Ima s_j&=\Ima w_j+2t\arg w_j\longrightarrow+\infty. \nonumber
\end{align}
The corresponding zeros $z_j=-\im(s_j-D/4)$ of $H_{D,-t}$ satisfy
\[
 \Ima z_j=\frac D4-\Rea s_j\longrightarrow-\infty.
\]
These are infinitely many distinct zeros; conjugation gives zeros with imaginary parts tending to $+\infty$. This holds for every $t>0$, so no negative time belongs to $S_D$ and $\Lambda_D\ge0$.

It remains to show that the infimum is attained. If $t_j\in S_D$ and $t_j\to t_0$, compact convergence in $t$ gives $H_{D,t_j}\to H_{D,t_0}$ uniformly on compact sets. The limit is not identically zero. The usual Hurwitz argument excludes nonreal zeros of the limit. We give the argument directly from Rouch\'e's theorem~\cite[Chapter~3, Theorem~4.3]{SS}: if the limit had a nonreal zero, choose a small closed disk around it, disjoint from the real axis, on whose boundary the limit does not vanish. Compact convergence and Rouch\'e's theorem would force $H_{D,t_j}$ to have a zero in this disk for all sufficiently large $j$, contradicting $t_j\in S_D$. Thus $S_D$ is closed. Together with nonemptiness, upward closure, and the absence of negative times, this proves
\[
 S_D=[\Lambda_D,\infty),\qquad
 0\le\Lambda_D=\Lambda(D)\le\Delta_K^2/2.
\]
\end{proof} 

\section{Positive time behavior. }
For $t>0$, we split $\xi_{D,t}$ into two parts. Insert the Gaussian identity  
\[
 e^{t u^2 } = \frac{1}{\sqrt{4 \pi t} } \int_\RR e^{-\frac{v^2}{4t} + vu } dv 
\]
into  Eq.~(\ref{equ:def_xiDt}), 
%\[
%    \xi_{D, t}(s) = \int_\RR  e^{t u^2 } K_D(u   ) e^{\left( s - \frac{D}{4}\right) u } du  
%\]
and exchange the order of integration to obtain 
\begin{align}
	\xi_{D,t}(s)
	& =\frac1{\sqrt{4\pi t}}
	\int_{\mathbb R}e^{-v^2/(4t)}\xi_D(s+v)\,dv. \nextline 
		&= \frac1{\sqrt{4\pi t}}
		\int_0^\infty e^{-v^2/(4t)}\xi_D(s+v)\,dv
		+\frac1{\sqrt{4\pi t}}
		\int_{-\infty}^0e^{-v^2/(4t)}\xi_D(s+v)\,dv.\nextline 
		& = \frac1{\sqrt{4\pi t}}
		\int_0^\infty e^{-v^2/(4t)}(\xi_D(s+v) + \xi_D(s - v) )    \,dv \nextline 
		&  = \frac1{\sqrt{4\pi t}}
		\int_0^\infty e^{-v^2/(4t)}\left(\xi_D(s+v) + \xi_D\lb \frac{D}{2} -s +v     \lk  \right)     \,dv \nextline 
		& = P_{D, t}(s) + P_{D, t}\lb \frac{D}{2} - s\lk  \label{equ:decomp}
\end{align} 
with 
\begin{align}
	P_{D, t}(s)  := \frac{1}{\sqrt{4\pi t }}  \int_0^\infty  e^{- \frac{v^2}{4t}  }  \xi_D (s + v )  dv. \nonumber
\end{align}

The exchange of integrals and the separate half-line integrals are justified by absolute convergence. Indeed, integrating the positive majorant first in $v$ gives
\[
 \frac{1}{\sqrt{4\pi t}}\int_\RR\int_\RR
 |K_D(u)|e^{(\Rea s-D/4)u}e^{-v^2/(4t)+vu}\,dv\,du
 =\int_\RR |K_D(u)|e^{tu^2+(\Rea s-D/4)u}\,du<\infty.
\]
This bound is uniform on compact sets of $s$. It proves that $P_{D,t}$ is entire. Since $\xi_D$ commutes with conjugation and the Gaussian weight is real, $P_{D,t}$ satisfies 
\begin{align}
P_{D, t}(\overline{s} ) =  \overline{P_{D, t} (s)}  \label{equ:P_conj}
\end{align} 

For the classical Riemann family, Ki, Kim, and Lee proved that, at each fixed positive time, all but finitely many zeros are real and simple~\cite{KKL,KKLabstract}. We use the following uniform estimate for the present family.
\begin{lemma}[Uniform positive-time estimate]
\label{lemma:uniform_positive_time}
Fix \(K=[D_-,D_+]\subset(0,\infty)\), a closed bounded interval
\(J\subset\mathbb R\), and \(I=[\epsilon,M]\subset(0,\infty)\).
Let \(s=\sigma+\im\tau\), where \(\sigma\in J\) and
\(\tau\to+\infty\). For every
\(0<\eta<\min(1,2\epsilon\log2)\), one has
\[
 P_{D,t}(s)=A_{D,t}(s)\bigl(1+E_{D,t}(s)\bigr),
 \qquad
 A_{D,t}(s)=2D\,\gamma_D(s)e^{t\Log^2(s/\pi)},
\]
and
\[
 |E_{D,t}(s)|+|E'_{D,t}(s)|\ll\tau^{-\eta}
\]
uniformly for \(D\in K\), \(t\in I\), and \(\sigma\in J\).
The derivative is with respect to the complex variable \(s\).
\end{lemma}

\begin{proof}
Write \(K=[D_-,D_+]\subset(0,\infty)\) and
\(I=[\epsilon,M]\subset(0,\infty)\). Enlarge the fixed interval \(J\)
by two units at each end, and denote the enlarged interval by \(J_*\).
We first prove the estimate for \(E_{D,t}\) with
\(\sigma\in J_*\). This enlargement will be used only at the last,
Cauchy-estimate step. All constants below are uniform in
\(D\in K\), \(t\in I\), and \(\sigma\in J_*\); they may depend on
\(K,I,J_*\) and on the fixed cutoffs chosen below.

Set
\[
 s=\sigma+\im\tau,\qquad
 L=\Log(s/\pi)=\ell+\im\beta,\qquad \tau\longrightarrow+\infty.
\]
Here \(\Log\) is the principal logarithm. Since \(\sigma\) is bounded,
\[
 \ell=\log(\tau/\pi)+O_{J_*}(\tau^{-2}),
 \qquad |\beta|\le\pi,
 \qquad |e^{-tL^2}|=e^{-t\ell^2+t\beta^2}.
\]
We use \(\xi_D=\gamma_D\zeta_D\), where
\(\gamma_D(w)=w(w-\frac D2)\pi^{-w}\Gamma(w)\).

\smallskip
\noindent\emph{Gamma-factor estimates.}
For every \(r\ge0\), the point \(w=s+r\) lies in a fixed sector
avoiding the negative real axis when \(\tau\) is sufficiently large.
Also \(|w|\ge\tau\). The logarithmic-derivative form of Stirling's
formula gives, uniformly on these horizontal rays,
\begin{align}
 \frac{\gamma_D'(w)}{\gamma_D(w)}
 &=\frac1w+\frac1{w-\frac D2}-\log\pi
       +\frac{\Gamma'(w)}{\Gamma(w)}
 \notag\\
 &=\Log(w/\pi)+O_K(|w|^{-1}).
 \label{equ:pos_log_derivative}
\end{align}
See \cite[Eq.~5.11.2]{DLMF}. The factors in \(\gamma_D\) have
neither zeros nor poles on these rays.

Fix \(B>0\), to be specified below. For \(0\le v\le B\log\tau\),
\begin{align}
 \frac{\gamma_D(s+v)}{\gamma_D(s)}
 &=\exp\left(\int_0^v
       \frac{\gamma_D'(s+r)}{\gamma_D(s+r)}\,dr\right)
 \notag\\
 &=\exp\left(vL+
       \int_0^v\int_0^r\frac{dq}{s+q}\,dr
       +O_K(v/\tau)\right)
 \notag\\
 &=e^{vL}\exp\left(O_K\left(\frac{v+v^2}{\tau}\right)\right)
 \notag\\
 &=e^{vL}\bigl(1+R_\gamma(s,v)\bigr),
 \qquad
 |R_\gamma(s,v)|\le C\frac{v+v^2}{\tau}.
 \label{equ:est_gamma_D}
\end{align}
Indeed, \(|s+q|\ge\tau\), so the double integral has modulus at
most \(v^2/(2\tau)\). Moreover,
\((v+v^2)/\tau=O((\log\tau)^2/\tau)=o(1)\) uniformly on this range;
this justifies the last line and, in particular, the required
\(O\)-term there.

We also need a bound valid for every \(v\ge0\).
Put \(R=\sup_{\sigma\in J_*}|\sigma|\). Taking real parts in
\eqref{equ:pos_log_derivative} and integrating yields
\begin{align}
 \log\left|\frac{\gamma_D(s+v)}{\gamma_D(s)}\right|
 &=\int_0^v\Rea\frac{\gamma_D'(s+r)}{\gamma_D(s+r)}\,dr
 \notag\\
 &\le\int_0^v\log(\tau+r+R)\,dr+\frac{Cv}{\tau}
 \notag\\
 &\le v\log(\tau+v+C)+Cv.
 \label{equ:pos_global_gamma}
\end{align}
Here we used \(|s+r|\le\tau+r+R\), discarded the negative
constant \(-\log\pi\), and enlarged \(C\) if necessary.

\smallskip
\noindent\emph{Choice of cutoffs and exact decomposition.}
Choose a fixed \(A_0>D_+/2+1\), so that the uniform
right-half-plane estimate from Lemma~\ref{lemma:bound_sigma}
is available. Choose \(V>0\) so that
\(\inf J_*+V\ge A_0\). Then, for every \(v\ge V\),
\begin{equation}
 \zeta_D(s+v)=2D\bigl(1+R_\zeta(s,v)\bigr),
 \qquad |R_\zeta(s,v)|\le C\,2^{-v}.
 \label{equ:est_zeta_2}
\end{equation}
This uses the uniform version of that lemma and
\(2D\ge2D_->0\). In particular, \(R_\zeta\) and \(\zeta_D(s+v)\)
are uniformly bounded on \(v\ge V\).

Now fix \(B>16M\), and put \(U=B\log\tau\).
For sufficiently large \(\tau\), \(V<U\). The exact identity is
\begin{equation}
 \frac{P_{D,t}(s)}{A_{D,t}(s)}
 =
 \frac{e^{-tL^2}}{\sqrt{4\pi t}}
 \int_0^\infty e^{-v^2/(4t)}
   \frac{\gamma_D(s+v)}{\gamma_D(s)}
   \frac{\zeta_D(s+v)}{2D}\,dv
 =I_1+I_2+I_3,
 \label{equ:pos_normalized_split}
\end{equation}
where the three integrals are over \([0,V]\), \([V,U]\),
and \([U,\infty)\), respectively.

\begin{enumerate}
\item \emph{The bounded range: \(E_1:=I_1\).}
By Lemma~\ref{lemma:zeta_vs}, applied to the fixed interval
\(\{\sigma+v:\sigma\in J_*,\,0\le v\le V\}\), there is a fixed
\(N\ge0\) such that
\[
 |\zeta_D(s+v)|\le C\tau^N\qquad(0\le v\le V).
\]
Equation~\eqref{equ:est_gamma_D} also gives
\[
 \left|\frac{\gamma_D(s+v)}{\gamma_D(s)}\right|
 \le C e^{v\ell}\le C\tau^V
 \qquad(0\le v\le V)
\]
for large \(\tau\). Consequently,
% Unreferenced equation label (inactive): \label{equ:pos_E1}
\begin{align}
 |E_1|
 &\le C\tau^{N+V}e^{-t\ell^2+t\beta^2}
 \notag\\
 &\le C\tau^{N+V}e^{-\epsilon\ell^2+M\pi^2}
 \le C e^{-c_1(\log\tau)^2} \nonumber
\end{align}
for some \(c_1>0\). The final inequality follows from
\(\ell=\log\tau-\log\pi+O(\tau^{-2})\): its negative quadratic
term in \(\log\tau\) dominates the fixed linear term
\((N+V)\log\tau\).

\item \emph{The middle range.}
Using \eqref{equ:est_gamma_D} and \eqref{equ:est_zeta_2},
\[
 I_2=\frac{e^{-tL^2}}{\sqrt{4\pi t}}
 \int_V^U e^{-v^2/(4t)+vL}
       (1+R_\gamma(s,v))(1+R_\zeta(s,v))\,dv.
\]
The full-line complex Gaussian identity is
% Unreferenced equation label (inactive): \label{equ:pos_full_gaussian}
\begin{equation}
 \frac{e^{-tL^2}}{\sqrt{4\pi t}}
 \int_{\mathbb R}e^{-v^2/(4t)+vL}\,dv=1. \nonumber
\end{equation}
For complex \(L\), this follows from the real Gaussian identity
by analytic continuation in \(L\); both sides are entire in \(L\).

Define the following exact error terms:
% Unreferenced equation label (inactive): \label{equ:pos_middle_errors}
\begin{align}
 E_{21}
 &=\frac{e^{-tL^2}}{\sqrt{4\pi t}}
       \int_{-\infty}^{V}e^{-v^2/(4t)+vL}\,dv,
 \notag\\
 E_{22}
 &=\frac{e^{-tL^2}}{\sqrt{4\pi t}}
       \int_U^\infty e^{-v^2/(4t)+vL}\,dv,
 \notag\\
 E_{23}
 &=\frac{e^{-tL^2}}{\sqrt{4\pi t}}
       \int_V^U e^{-v^2/(4t)+vL}
          R_\gamma(s,v)(1+R_\zeta(s,v))\,dv,
 \notag\\
 E_{24}
 &=\frac{e^{-tL^2}}{\sqrt{4\pi t}}
       \int_V^U e^{-v^2/(4t)+vL}R_\zeta(s,v)\,dv. \nonumber
\end{align}
Then
\begin{equation}
 I_2=1-E_{21}-E_{22}+E_{23}+E_{24}.
 \label{equ:pos_middle_exact}
\end{equation}
The product \(R_\gamma R_\zeta\) is included in \(E_{23}\).
Thus no cancellation-dependent comparison between complex error
integrals is needed.

To estimate these terms, observe the exact absolute-value identity
\begin{equation}
 \left|
 \frac{e^{-tL^2}}{\sqrt{4\pi t}}
          e^{-v^2/(4t)+vL}\right|
 =
 \frac{e^{t\beta^2}}{\sqrt{4\pi t}}
       e^{-(v-2t\ell)^2/(4t)}.
 \label{equ:pos_gaussian_density}
\end{equation}
The integral of this density over \(\mathbb R\) is
\(e^{t\beta^2}\le e^{M\pi^2}\).

For \(E_{21}\) and \(E_{22}\), the center \(2t\ell\) satisfies,
uniformly for large \(\tau\),
\[
 2t\ell-V\ge\epsilon\log\tau,\qquad
 U-2t\ell\ge(B-3M)\log\tau.
\]
For \(d>0\), the elementary Gaussian-tail inequality gives
\[
 \int_d^\infty e^{-r^2/(4t)}\,dr
 \le\frac{2t}{d}e^{-d^2/(4t)}
 \le\frac{2M}{d}e^{-d^2/(4M)}.
\]
Applying this after translation by \(2t\ell\) in
\eqref{equ:pos_gaussian_density}, we obtain
% Unreferenced equation label (inactive): \label{equ:pos_E21_E22}
\begin{equation}
 |E_{21}|+|E_{22}|
 \le C e^{-c_2(\log\tau)^2} \nonumber
\end{equation}
for some \(c_2>0\).

For \(E_{23}\), the uniform bound on \(R_\zeta\), together with
\(V\le v\le U=B\log\tau\), gives
\[
 |R_\gamma(s,v)(1+R_\zeta(s,v))|
 \le C\frac{(\log\tau)^2}{\tau}.
\]
Integrating \eqref{equ:pos_gaussian_density} therefore yields
% Unreferenced equation label (inactive): \label{equ:pos_E23}
\begin{equation}
 |E_{23}|\le C\frac{(\log\tau)^2}{\tau}. \nonumber
\end{equation}

For \(E_{24}\), use
\(|R_\zeta(s,v)|\le C e^{-v\log2}\). Taking absolute values and
extending this positive majorant from \([V,U]\) to \(\mathbb R\),
we find
% Unreferenced equation label (inactive): \label{equ:pos_E24}
\begin{align}
 |E_{24}|
 &\le
 \frac{C e^{-t(\ell^2-\beta^2)}}{\sqrt{4\pi t}}
 \int_{\mathbb R}e^{-v^2/(4t)+v(\ell-\log2)}\,dv
 \notag\\
 &=C\exp\left[-2t\ell\log2
               +t\bigl((\log2)^2+\beta^2\bigr)\right]
 \notag\\
 &\le C\tau^{-2\epsilon\log2}. \nonumber
\end{align}
The last inequality uses \(t\in[\epsilon,M]\),
\(|\beta|\le\pi\), and
\(\ell=\log(\tau/\pi)+O(\tau^{-2})\).

\item \emph{The unbounded range: \(E_3:=I_3\).}
Since \(v\ge U\ge V\), the factor \(\zeta_D(s+v)/(2D)\) is uniformly
bounded. Equation~\eqref{equ:pos_global_gamma} gives
\[
 |E_3|
 \le C e^{-t(\ell^2-\beta^2)}
 \int_U^\infty
 \exp\left[-\frac{v^2}{4t}
            +v\log(\tau+v+C)+Cv\right]\,dv.
\]
We verify the domination of the exponent on the whole unbounded
interval, not just for \(v=O(\log\tau)\).

If \(U\le v\le\tau\), then for sufficiently large \(\tau\),
\[
 \log(\tau+v+C)+C
 \le\log(2\tau+C)+C\le2\log\tau.
\]
Since \(B>16M\) and \(v\ge B\log\tau\),
\[
 v\log(\tau+v+C)+Cv
 \le2v\log\tau\le\frac{v^2}{8M}.
\]
If \(v\ge\tau\), then \(\tau+v+C\le2v+C\), and, uniformly for
all sufficiently large \(v\),
\[
 \log(2v+C)+C\le\frac{v}{8M}.
\]
The same bound follows in this range. Thus for every \(v\ge U\),
\[
 -\frac{v^2}{4t}+v\log(\tau+v+C)+Cv
 \le-\frac{v^2}{4M}+\frac{v^2}{8M}
 =-\frac{v^2}{8M}.
\]
Also \(\ell^2\ge\beta^2\) for sufficiently large \(\tau\), so the
normalizing factor \(e^{-t(\ell^2-\beta^2)}\) is at most \(1\).
Consequently,
% Unreferenced equation label (inactive): \label{equ:pos_E3}
\begin{align}
 |E_3|
 &\le C\int_U^\infty e^{-v^2/(8M)}\,dv
 \le \frac{4CM}{U}e^{-U^2/(8M)}
 \notag\\
 &\le C e^{-c_3(\log\tau)^2} \nonumber
\end{align}
for some \(c_3>0\).
\end{enumerate}

Combining \eqref{equ:pos_normalized_split} and
\eqref{equ:pos_middle_exact}, the exact total error is
\[
 E_{D,t}(s)=E_1-E_{21}-E_{22}+E_{23}+E_{24}+E_3.
\]
All the preceding estimates are uniform on \(J_*\). Hence, with
\(c=\min(c_1,c_2,c_3)>0\),
\begin{equation}
 |E_{D,t}(s)|
 \le C\left(
       \frac{(\log\tau)^2}{\tau}
       +\tau^{-2\epsilon\log2}
       +e^{-c(\log\tau)^2}
       \right).
 \label{equ:pos_error_budget}
\end{equation}
For every \(0<\eta<\min(1,2\epsilon\log2)\), all three summands
are \(O(\tau^{-\eta})\).

Finally, on the enlarged strip at sufficiently large height,
the principal logarithm and \(A_{D,t}\) are analytic and
\(A_{D,t}\ne0\). Thus
\(E_{D,t}=P_{D,t}/A_{D,t}-1\) is analytic there.
If \(\Rea s\in J\), the circle \(|w-s|=1\) lies in the enlarged
strip and has imaginary coordinates in \([\tau-1,\tau+1]\).
Cauchy's formula gives
\[
 E'_{D,t}(s)
 =\frac1{2\pi\im}
       \int_{|w-s|=1}\frac{E_{D,t}(w)}{(w-s)^2}\,dw,
\]
and consequently
\[
 |E'_{D,t}(s)|
 \le\sup_{|w-s|=1}|E_{D,t}(w)|
 \le C(\tau-1)^{-\eta}
 \ll\tau^{-\eta}.
\]
Together with \eqref{equ:pos_error_budget}, this proves
\[
 |E_{D,t}(s)|+|E'_{D,t}(s)|\ll\tau^{-\eta}
\]
uniformly for \(D\in K\), \(t\in I\), and \(\sigma\in J\).
\end{proof}
   We have the following 

\begin{corollary}\label{coro:mono}
Fix $K,I,J$ as in Lemma~\ref{lemma:uniform_positive_time}. There exists a common $T>0$ such that, uniformly for $D\in K$, $t\in I$, and $\sigma\in J$, $\tau>T$ implies 
	\begin{enumerate}
		\item $ P_{D, t}( \sigma + \im \tau ) \neq 0 $; 
		\item $  \frac{\partial }{\partial \sigma }|P_{D, t}  (\sigma + \im  \tau ) | > 0 $. 
	\end{enumerate}
	
	\begin{proof}
		1.  By  Lemma \ref{lemma:uniform_positive_time}, in 
		\begin{align}
			P_{D, t} (s) = A_{D, t}(s ) ( 1 + E_{D, t}(s)    ) ,  \label{equ:PAE}
		\end{align}
		one can find $T_1  > 0$ such that  $\Ima s>T_1\implies |E_{D,t}(s)|<1/2$; and the explicit formula shows that $A_{D,t}(s)$ has no zeros for $ \Im s > T_2$, choose $T=\max\{T_1,T_2\}$. Then $|1+E_{D,t}(s)|\ge1/2$, so
\[
 |P_{D,t}(s)|\ge\frac12|A_{D,t}(s)|>0\qquad(\Ima s>T).
\]
The nonvanishing of $A_{D,t}$ follows from $D>0$, the nonvanishing of the exponential, and the fact that $\gamma_D$ has no zeros or poles at these heights. 
		2. Taking the logarithmic derivative of Eq.~(\ref{equ:PAE}),  we have 
		\begin{align}
		    \frac{P_{D, t}'(s) }{P_{D, t}(s)   } = \frac{\gamma_D'(s) }{\gamma_D(s)} + 2 t \frac{\Log(s / \pi )}{s} + \frac{E'_{D, t}(s)}{1 + E_{D, t}(s )   } . \nonumber
\end{align} 
		Since $P_{D,t}$ is holomorphic, its derivative along the horizontal direction is $P_{D,t}'$. Taking real parts of the logarithmic derivative therefore gives 
		\begin{align}
			\frac{\partial }{\partial \sigma } \log | P_{D, t} ( \sigma + \im \tau ) | = \log( \tau / \pi  ) + O\left( \frac{\log \tau  }{\tau  } \right)  + O(\tau ^{-\eta }) \nonumber
\end{align}
		The leading term tends to $+\infty$, while both error terms tend to zero. Thus the expression is positive for sufficiently large $\tau$, uniformly in the stated parameter ranges. Since $P_{D,t}\ne0$, the modulus itself is also strictly increasing in $\sigma$. 
	\end{proof}
\end{corollary}

We can now prove the second part of the theorem. 
\paragraph{Proof of part 2 of the main theorem.  }
 \begin{proof}
 	Fix compact intervals $K=[D_-,D_+]\subset(0,\infty)$ and $I=[\epsilon,M]\subset(0,\infty)$. Suppose $s_0=\sigma+\im\tau$ is a zero of $\xi_{D,t}$, with $D\in K$ and $t\in I$. By Eq.~(\ref{equ:global_strip}),
\[
 |\sigma-D/4|\le\Delta_K.
\]
Both $\sigma$ and $D/2-\sigma$, together with the interval between them, therefore belong to the fixed interval
\[
 J=[D_-/4-\Delta_K,\ D_+/4+\Delta_K].
\]
We use Corollary~\ref{coro:mono} on this interval. By Eqs.~(\ref{equ:decomp}) and (\ref{equ:P_conj}),  
 	\[
 	    |P_{D, t} (\sigma + \im \tau ) | =  \left|    P_{D, t} \left( \frac{D}{2} - \sigma + \im \tau     \right)    \right|
 	\]
 	For sufficiently large positive $\tau$, Corollary~\ref{coro:mono} says that $|P_{D,t}(\sigma+\im\tau)|$ is strictly increasing in $\sigma$. Equal moduli therefore force 
 	\(
 	    \sigma = \frac{D}{2} - \sigma 
 	\), or 
 	\begin{align}
 		\sigma = \frac{D }{4 } \nonumber
\end{align}
 	Thus all zeros with sufficiently large positive $\Rea z=\tau$ are real, with a common cutoff for $D\in K$ and $t\in I$.  
 	
    To prove simplicity, write $P=P_{D,t}$ for fixed $D,t$ and consider 
    \begin{align}
    	H_{D, t}(z  ) &= \xi_{D, t} \left(   \frac{D}{4} + \im z \right)\nextline 
    	& = P\left(  \frac{D}{4} + \im z    \right) + P\left( \frac{D}{4} - \im z \right) \nextline 
    	& = P\left(  \frac{D}{4} + \im z   \right)  + \overline{P\left(  \frac{D}{4} + \im z   \right)  }\nextline 
    	& = 2 \Re  P\left(  \frac{D}{4} + \im z   \right),  \label{equ:HRP}
    \end{align}
    where $z \in \RR$. 
    Let $z_0>T$ be one of these real zeros. Equation~(\ref{equ:HRP}) gives $\Rea P(D/4+\im z_0)=0$, and Corollary~\ref{coro:mono} gives $P(D/4+\im z_0)\ne0$. Hence $P(D/4+\im z_0)=\im R_0$ for a real number $R_0\ne0$. We calculate 
    \begin{align}
    	H'_{D, t}(z_0)  & = 2 \Re \left[    \im  P'\left(  \frac{D}{4} + \im z_0    \right)     \right] \nextline 
    	& = 2 \Re \left[ \im  P\left(  \frac{D}{4} + \im z_0  \right)   
    	 \frac{P'\left(  \frac{D}{4} + \im z_0   \right)}
    	 {P\left(  \frac{D}{4} + \im z_0    \right)}  \right] \nextline 
    	 & = -2 R_0 \Re  \frac{P'\left(  \frac{D}{4} + \im z_0   \right)}
    	 {P\left(  \frac{D}{4} + \im z_0    \right)}  \nextline 
    	 & = -2 R_0 \left(   \log( z_0 / \pi  ) + O\left( \frac{\log z_0}{z_0} \right)  + O(z_0^{-\eta })      \right) \nonumber
\end{align}
    Thus $H'_{D,t}(z_0)\ne0$: the real-part factor is strictly positive at sufficiently large height, and $R_0\ne0$. Conjugation in the $s$-plane gives the same conclusions for negative $\tau$. Since $\Ima s=\Rea z$, this covers all zeros with $|\Rea z|>T$ and proves part~2. 
 \end{proof}
 
 \begin{lemma}[Splitting under a decrease of time]\label{lem:multiple}
 	If \(H_{D,t_0}(x_0)=0\) with \(x_0\in\RR\) of multiplicity
 	\(m\ge2\), then for every sufficiently small \(h>0\),
 	\(H_{D,t_0-h}\) has a nonreal zero near \(x_0\).
 	In particular all zeros at \(t_0>\Lambda(D)\) are simple.
 \end{lemma}
 
\begin{proof}
	For simplicity, write $f(z)=H_{D,t_0}(z)$. Since $H_{D, t}(z) $ satisfies the backward heat equation, we have 
	\begin{align}
		H_{D,t_0-h}(z)=e^{h\partial_z^2}f(z) = \sum_{k = 0}^\infty  \frac{h^k }{ k! } f^{(2k )} (z) \label{equ:heat_exp} 
	\end{align}
	The Fourier representation justifies Eq.~(\ref{equ:heat_exp}) with absolute and locally uniform convergence. More explicitly,
\begin{align}
 \sum_{k=0}^\infty\frac{|h|^k}{k!}|f^{(2k)}(z)|
 &\le \int_\RR |K_D(u)|e^{t_0u^2+|\Ima z||u|}
       \sum_{k=0}^\infty\frac{|h|^k|u|^{2k}}{k!}\,du\nextline
 &=\int_\RR |K_D(u)|e^{(t_0+|h|)u^2+|\Ima z||u|}\,du<\infty. \nonumber
\end{align}
The same bound holds uniformly when $h,z$ lie in compact sets. Since $\partial_z^{2k}e^{\im zu}=(-1)^ku^{2k}e^{\im zu}$, summing the derivatives inside the integral gives $e^{-hu^2}$ and hence precisely $H_{D,t_0-h}$. In particular, the sign of the operator is positive because time is decreased.

	Let $x_0$ be a zero of $f$ of multiplicity $m$. Then 
	\begin{align}
		f(x_0 +  \eta   )  = b_m \eta^m   + O ( \eta^{m + 1}   ), b_m = \frac{f^{(m)}(x_0 )}{ m! }  \neq 0 . \nonumber
\end{align}
	
	Let $h=\epsilon^2$ and $\eta=\epsilon w$, with $\epsilon>0$. 
	Expanding each $f^{(2k)}(z)$ around $z=x_0$ gives 
	\begin{align}
		H_{D, t_0 - h } (x_0 +  \eta ) = \sum_{k,j \ge 0} \frac{f^{(2k+j)}(x_0)   }{k! j! }  \epsilon^{2k + j  } w^j. \nonumber
\end{align} 
	All terms with $2k+j<m$ vanish because $f^{(n)}(x_0)=0$ for $n<m$. The leading terms are exactly those with $2k+j=m$, for which $f^{(2k+j)}(x_0)=m!b_m$. Therefore, uniformly on each fixed disk $|w|\le W$, 
	\begin{align}
		H_{D,t_0-\epsilon^2}  (x_0 + \epsilon w ) = b_m Q_m(w ) \epsilon^m + O(\epsilon^{m + 1}) \nonumber
\end{align} 
	The remainder estimate follows from joint analyticity in $(h,\eta)$. After substituting $h=\epsilon^2$ and $\eta=\epsilon w$, all terms beyond weighted degree $m$ have powers at least $\epsilon^{m+1}$. Cauchy's bound on a fixed small circle in $\epsilon$ gives an $O_W(\epsilon^{m+1})$ remainder, uniformly for $|w|\le W$. The polynomial is 
	\begin{align}
		Q_m(w ) = \sum_{k = 0}^{  \lfloor  m / 2 \rfloor    }  \frac{ m!    }{k! (m - 2k) ! } w^{m -  2k }. \nonumber
\end{align} 
	The leading terms of $Q_m(w)$ are 
	\begin{align}
		Q_m(w ) = w^m  + m(m - 1) w^{m-2} + ... \nonumber
\end{align}
	The coefficient of $w^{m-1}$ is zero. By Vieta's formula,  we have 
	\begin{align}
		\sum_{j=1}^m w_j^2 = \left( \sum_{j = 1}^m  w_j \right)^2 - 2 \sum_{j< k } w_j w_k = -2 m(m - 1) < 0 \nonumber
\end{align}
	for the roots $w_j $  of $Q_m(w)$. If all these roots were real, the sum of their squares would be nonnegative. Thus $Q_m$ has a nonreal root $w_*$. Choose a small closed disk $B$ around $w_*$ that does not meet the real axis and has no zeros of $Q_m$ on its boundary. The scaled estimate gives
\[
 \epsilon^{-m}H_{D,t_0-\epsilon^2}(x_0+\epsilon w)
       =b_mQ_m(w)+O_W(\epsilon)
\]
uniformly on $B$. For every sufficiently small $\epsilon>0$, the error on $\partial B$ is smaller than $\min_{\partial B}|b_mQ_m|$. Rouch\'e's theorem therefore gives a zero $w_\epsilon\in B$ of the scaled function. Consequently,
\[
 z_\epsilon=x_0+\epsilon w_\epsilon,\qquad
 H_{D,t_0-\epsilon^2}(z_\epsilon)=0.
\]
Since $B$ does not meet the real axis, $\Ima z_\epsilon=\epsilon\Ima w_\epsilon\ne0$. Also $z_\epsilon\to x_0$ because $B$ is bounded. This proves the first assertion for every sufficiently small $h=\epsilon^2>0$.

Finally, if $t_0>\Lambda(D)$, choose $h$ so small that $0<h<t_0-\Lambda(D)$. Then $t_0-h>\Lambda(D)$, and part~1 of Theorem~\ref{the:main} says that $H_{D,t_0-h}$ has only real zeros. A multiple real zero at $t_0$ would contradict the splitting result just proved. All zeros at $t_0$ are already real, so they must all be simple. 
\end{proof}

\begin{lemma}[Stability in a bounded rectangle]\label{lem:compact}
	Let \(f\) be a nonzero real entire function with no zeros on
	the boundary of a closed rectangle symmetric about \(\RR\).
	Suppose its zeros in the rectangle are real and simple. Every
	real entire \(g\) sufficiently close to \(f\) uniformly on
	the rectangle has the same number of zeros there, all real
	and simple.
\end{lemma}

\begin{proof}
	The rectangle contains finitely many zeros of \(f\). Choose one
	small closed disk around each, real-centered, pairwise disjoint
	and interior to the rectangle. Let \(C\) be the rectangle with
	the disk interiors removed, and let \(m=\min_{z\in C}|f(z)|>0\).
	For \(\sup|g-f|<m/2\), the triangle inequality gives \(|g(z)|\ge |f(z)|-|g(z)-f(z)|>m/2\) on \(C\), so \(g\) has no zeros there.
	On each disk boundary \( |g-f|<|f| \), so Rouch\'e gives one
	zero counted with multiplicity in the disk. If it were nonreal,
	its conjugate would be a second zero in the same disk, since the disk has a real center. This contradicts the count of one with multiplicity. The zero is therefore real and simple. This also
	covers the case of no zeros of \(f\) by taking \(C\) to be the
	whole rectangle.
\end{proof}

We can now prove the third part of the theorem. 
\paragraph{Proof of part 3 of the main theorem.}
\begin{proof}
Fix $D_0>0$. We prove the two semicontinuity inequalities separately. The compact convergence in $D$ used below follows from the kernel majorant established after Eq.~(\ref{equ:est_K_D}).

\emph{Lower semicontinuity.}
Let $\delta>0$ and put $t_l=\Lambda(D_0)-\delta$. Since $t_l<\Lambda(D_0)$, part~1 of Theorem~\ref{the:main} implies that $H_{D_0,t_l}$ has a nonreal zero $z_l$. Choose a small closed disk $B_l$ around $z_l$ such that $B_l$ does not meet the real axis and $H_{D_0,t_l}$ has no zeros on $\partial B_l$. Let
\[
 m_l=\min_{z\in\partial B_l}|H_{D_0,t_l}(z)|>0.
\]
By compact convergence, there is a neighborhood of $D_0$ in which
\[
 \sup_{z\in B_l}|H_{D,t_l}(z)-H_{D_0,t_l}(z)|<m_l/2.
\]
Rouch\'e's theorem gives at least one zero of $H_{D,t_l}$ in $B_l$. That zero is nonreal because $B_l$ is disjoint from the real axis. Hence $t_l\notin S_D$, and
\[
 \Lambda(D)>t_l=\Lambda(D_0)-\delta
\]
for every sufficiently close $D$. Since $\delta>0$ was arbitrary,
\begin{align}
 \liminf_{D\to D_0}\Lambda(D)\ge\Lambda(D_0). \nonumber
\end{align}

\emph{Upper semicontinuity.}
Let $\delta>0$ and put $t_h=\Lambda(D_0)+\delta$. By part~1, $\Lambda(D_0)\ge0$, so $t_h>0$. Fix a compact dimension interval $K\subset(0,\infty)$ containing $D_0$ in its interior, and a compact positive time interval $I$ containing $t_h$; for example, $I=[t_h/2,2t_h]$. Part~2 gives a common $T>0$ such that
\[
 D\in K,\quad H_{D,t_h}(z)=0,\quad |\Rea z|>T
 \quad\Longrightarrow\quad z\in\RR.
\]
At $D=D_0$, all zeros of $H_{D_0,t_h}$ are real by part~1 and simple by Lemma~\ref{lem:multiple}.

Choose $T_1>T$ such that neither $T_1$ nor $-T_1$ is a zero of $H_{D_0,t_h}$. This is possible because the zeros are isolated. Let
\[
 \mathcal R=\{z\in\CC:|\Rea z|\le T_1,\ |\Ima z|\le\Delta_K+1\}.
\]
Equation~(\ref{equ:global_strip}) puts all zeros of $H_{D,t_h}$ in $|\Ima z|\le\Delta_K$, uniformly for $D\in K$. Thus the two horizontal sides of $\mathcal R$ contain no zeros. At $D_0$, the two vertical sides also contain no zeros: all zeros are real, and their intersections with the real axis are $\pm T_1$, which were chosen to avoid zeros. The reference function therefore has no zeros on the whole boundary of $\mathcal R$.

Apply Lemma~\ref{lem:compact} to
\[
 f(z)=H_{D_0,t_h}(z),\qquad g(z)=H_{D,t_h}(z).
\]
Compact convergence in $D$ makes these functions uniformly close on $\mathcal R$ for every sufficiently close $D$. It follows that all zeros of $H_{D,t_h}$ inside $\mathcal R$ are real and simple.

We must also check the complement of the rectangle. If $|\Ima z|>\Delta_K+1$, Eq.~(\ref{equ:global_strip}) excludes a zero. Every remaining point outside $\mathcal R$ has $|\Rea z|>T_1>T$, where the uniform high-zero result makes every zero real. The rectangle and these two outside regions cover the whole plane. Therefore $H_{D,t_h}$ has only real zeros for every $D$ in one sufficiently small neighborhood of $D_0$. Thus
\[
 \Lambda(D)\le t_h=\Lambda(D_0)+\delta
\]
in that neighborhood, and
\begin{align}
 \limsup_{D\to D_0}\Lambda(D)\le\Lambda(D_0). \nonumber
\end{align}
Together with the lower bound, this proves continuity.

If $\Lambda(D_0)=0$, the same argument first fixes $t_h=\delta>0$ and only then lets $\delta\downarrow0$. The height cutoff and the size of the dimension neighborhood may depend on $\delta$; no uniform estimate as $t_h\downarrow0$ is needed.
\end{proof}


\begin{thebibliography}{10}
		
		
		\bibitem{Dobner}
		A.~Dobner, A proof of Newman's conjecture for the extended
		Selberg class, \emph{Acta Arith.} \textbf{201} (2021), 29--62.
		\href{https://doi.org/10.4064/aa200603-23-7}{DOI},
		\href{https://arxiv.org/abs/2005.05142v2}{arXiv:2005.05142v2}.
		
		\bibitem{dB}
		N.~G. de~Bruijn, The roots of trigonometric integrals,
		\emph{Duke Math. J.} \textbf{17} (1950), 197--226.
		\href{https://doi.org/10.1215/S0012-7094-50-01720-0}{DOI},
		\href{https://repository.tudelft.nl/file/File_524a4d3c-0858-4c55-b425-8c8ce1fb89da}
		{repository copy}.
		
		\bibitem{Newman}
		C.~M. Newman, Fourier transforms with only real zeros,
		\emph{Proc. Amer. Math. Soc.} \textbf{61} (1976), 245--251.
		\href{https://www.jstor.org/stable/2041319}{journal record},
		\href{https://sites.math.northwestern.edu/~auffing/papers/Newman.pdf}
		{journal PDF}.
		
		\bibitem{DLMF}
		NIST Digital Library of Mathematical Functions,
		\href{https://dlmf.nist.gov/5.11}{Section~5.11},
		\href{https://dlmf.nist.gov/20.5}{Section~20.5}, and
		\href{https://dlmf.nist.gov/20.7}{Section~20.7}.
		Accessed 16 December 2026.
		
		\bibitem{KKL}
		H.~Ki, Y.-O.~Kim and J.~Lee, On the de Bruijn--Newman constant,
		\emph{Adv. Math.} \textbf{222} (2009), 281--306.
		\href{https://doi.org/10.1016/j.aim.2009.04.003}{DOI},
		\href{https://www.sciencedirect.com/science/article/pii/S0001870809001133}
		{published abstract}.
		
		\bibitem{KKLabstract}
		H.~Ki, Y.-O.~Kim and J.~Lee, Zeros of Fourier integrals and the
		de Bruijn--Newman constant, abstract of a talk at the
		9th Hokkaido--Seoul National University Joint Symposium,
		Sapporo, 23 February 2007, presented by Y.-O.~Kim.
		\href{https://www.math.sci.hokudai.ac.jp/coe/sympo/070223/abst/Y.O.Kim.pdf}
		{Authors' conference abstract}.
		
		\bibitem{LR}
		J.~C. Lagarias and E.~Rains, On a two-variable zeta function for
		number fields, \emph{Ann. Inst. Fourier} \textbf{53} (2003),
		1--68. \href{https://doi.org/10.5802/aif.1939}{DOI},
		\href{https://www.numdam.org/item/AIF_2003__53_1_1_0/}{journal text}.
		
		\bibitem{RT}
		B.~Rodgers and T.~Tao, The de Bruijn--Newman constant is non-negative,
		\emph{Forum Math. Pi} \textbf{8} (2020), e6.
		\href{https://doi.org/10.1017/fmp.2020.6}{DOI}.
		
		\bibitem{TS}
		I.~Trav\v{e}nec and L.~\v{S}amaj,
		Generation of off-critical zeros for hypercubic Epstein zeta-functions,
		\emph{Appl. Math. Comput.} \textbf{413} (2022), 126611.
		\href{https://doi.org/10.1016/j.amc.2021.126611}{DOI},
		\href{https://arxiv.org/abs/1909.07112v2}{arXiv:1909.07112v2}.
		
	\bibitem{Levin}
B.~Ya. Levin, \emph{Distribution of Zeros of Entire Functions},
revised ed., Translations of Mathematical Monographs, vol.~5,
American Mathematical Society, Providence, RI, 1980.
\href{https://www.ams.org/books/mmono/005/mmono005-endmatter.pdf}
{Publisher's bibliographic record}.

\bibitem{SS}
E.~M. Stein and R.~Shakarchi, \emph{Complex Analysis},
Princeton Lectures in Analysis, vol.~II,
Princeton University Press, Princeton, NJ, 2003.
\href{https://press.princeton.edu/books/hardcover/9780691113852/complex-analysis}
{Publisher's record}.

\end{thebibliography}
\end{document}